# Recipient vegetation predicts plant naturalisation and informs invasion screening

**Peng Sun**[1,*] and **Philip B. Holden**[2]

[1] Institute of Environmental Sciences, Leiden University, Van Steenis Building, Einsteinweg 2, 2333 CC Leiden, The Netherlands

[2] School of Environment, Earth and Ecosystem Sciences, Faculty of Science, Technology, Engineering and Mathematics, The Open University, Walton Hall, Milton Keynes MK7 6AA, UK

[*]*Corresponding author:* Peng Sun (sunpeng18@mails.ucas.ac.cn)

## Abstract

Recipient vegetation records the conditions under which plants assemble, yet global predictions of plant naturalisation rarely use its species composition directly. We learned 128-dimensional species representations from 1.1 million vegetation plots and occurrence cells. Across 170 regions, a recommendation model using recipient composition ranked recorded naturalisations above unlabelled candidates more accurately than a climate, water and soil model when naturalisation records of test species were withheld (positive–unlabelled area under the receiver operating characteristic curve, 0.980 versus 0.880), an advantage that persisted after geographic exclusion. Similarity to the best-matching assemblage and to its closest resident was positively associated with naturalisation and, among naturalised species, with invasive designation. A separate model trained on explicit invasion assessments achieved a mean area under the curve of 0.899 across 54 held-out countries with both assessment classes. Across 83 countries, the naturalisation model recovered more known invaders than the invasion model when 100 candidates were screened, whereas the difference at ten candidates was uncertain. We ranked candidates for 957 regions, mapped priorities for individual species and identified their closest matches in the local flora. Recipient vegetation can therefore inform screening, with the choice of model depending on the assessment and the number of candidates examined.

## Introduction

Global analyses have linked alien-plant naturalisation to climate, land use, socioeconomic pressure and species attributes.[1–5] These predictors capture important limits on establishment, but they do not directly represent the ecological context into which an alien species arrives. Naturalisation requires conditions that support establishment and persistence. Among established species, ecological compatibility may also shape population growth and spread.[6,7]

The species composition of recipient vegetation summarises realised assemblages shaped by environmental conditions, dispersal and interactions among species.[8,9] Similarity to recipient vegetation can indicate that an arriving species is suited to local environments, habitats or assemblage structure,[10–12] while resemblance to individual residents can reflect overlapping resource requirements, shared enemies or dependencies on mutualists.[13–15] Therefore, comparing an alien plant with both the whole assemblage and its individual residents provides complementary descriptions of its ecological context. These relationships vary among communities and are challenging to integrate into a quantitative framework that applies across species and regions.

Species co-occurrence data provide a way to represent these ecological relationships globally. Co-occurrence can capture the joint effects of environmental filtering, dispersal and biotic interactions.[16,17] Following the distributional hypothesis used in natural language processing, where an entity is represented by the contexts in which it appears,[18,19] plant species can be embedded by the assemblages in which they occur. Learned across many plots and occurrence cells, these numerical vectors place species and communities in shared coordinates. A species vector describes its observed associations across communities and reflects its ecological attributes and preferred contexts,[8] while the mean of resident species vectors describes the ecological context of an assemblage.[8,20] This places species–community and species–species comparisons within the same representation,[21] paralleling recent Earth-observation models that learn large-scale species and habitat embeddings from remote sensing.[22]

The expansion of global vegetation-plot archives,[23] occurrence datasets from the Global Biodiversity Information Facility (GBIF) and regional alien-flora databases[24] makes such comparisons possible at a global scale. We learned species embeddings from approximately 1.1 million vegetation plots and occurrence cells and evaluated naturalisation across countries and subnational regions represented in the Global Naturalized Alien Flora database (GloNAF). We asked whether recipient vegetation predicts naturalisation better than abiotic predictors, whether this information transfers across species and geography, and how similarity to communities and their residents relates to naturalisation and invasive designation. Specifically, we tested whether greater community fit distinguishes invasive species from other naturalised plants. Recommendation algorithms learn from observed associations to rank possible new ones. Here, species are the candidate items and regions, described by their vegetation, are the recipients.[25] We fitted two separate recommendation models, one to GloNAF naturalisation records and the other to explicit invasion assessments from the Global Invasive Species Database (GISD), then queried this shared species–community space for priority regions, candidate species and resident ecological references.

# Results

## A species–community representation learned from co-occurrence

Species embeddings were trained on plant co-occurrence in an integrated corpus combining sPlotOpen vegetation plots, Forest Inventory and Analysis plots, National Ecological Observatory Network plots and cleaned GBIF occurrence cells. Together these sources contained 23,129,273 records of species presence in 1,474,793 vegetation plots and occurrence cells. The input catalogue represented 99,715 species names separately and pooled names recorded fewer than three times into 7,322 genus-level placeholders (Methods and Supplementary Fig. 1a). After excluding assemblages with fewer than three distinct entries, 1,123,099 assemblages remained for training. The 128-dimensional embeddings were learned by masked-member prediction, with family, genus and species components, without naturalisation or invasion labels, traits or abiotic predictors (Fig. 1a). Averaging the stored vectors of an assemblage’s resident species provided its community embedding.

We compared composition and abiotic predictors on the same sPlotOpen plots. A broader test combined vegetation plots with GBIF occurrence cells (Supplementary Fig. 1b,c). Before evaluating each candidate we removed it and its verified synonyms from the recipient assemblages. A separate geographic test also excluded records from reserved five-degree cells during embedding training (Supplementary Note 1 and Supplementary Table 1).

## Recipient vegetation predicts naturalisation

We trained a recommendation model to rank candidate species for each region using species embeddings and the composition of recipient vegetation (Fig. 1b). We compared this model with a model using 36 climate, water-balance and soil predictors and a model combining both inputs. All three used the same eligible evaluation plots, species, labels and partitions (Methods, Supplementary Notes 2 and 3 and Supplementary Table 2).

When we withheld all positive naturalisation records of test species, the composition model achieved a positive–unlabelled area under the receiver operating characteristic curve (PU-AUC) of 0.980 (95% confidence interval (CI) 0.976–0.984) across 170 regions in 70 countries. The abiotic model achieved 0.880 (0.867–0.892) and the combined model 0.938 (0.928–0.947). PU-AUC measures how often a recorded naturalisation outranks an eligible candidate with no naturalisation record. Composition gave the highest PU-AUC in all nine combinations of evaluation split and geographic coverage (Supplementary Table 3), although the ordering could differ for short lists: in the same held-out-species test, the combined model recovered 15.1% of recorded naturalisations among the first ten candidates, compared with 12.8% for composition and 2.3% for abiotic predictors.

The PU-AUC advantage over abiotic predictors persisted when evaluation areas were excluded from embedding training. We removed vegetation-plot and occurrence-cell records from 92 reserved five-degree cells and evaluated the resulting embeddings in those areas. In these cells, held-out-species PU-AUC was 0.980 for the composition-based model and 0.860 for abiotic predictors across 60 regions in 15 countries (Supplementary Table 3). In the broader regional test, which also included regions lacking complete environmental inputs, held-out-species PU-AUC was 0.984 across 625 regions under the full-corpus tier and 0.974 across 186 regions under geographic exclusion (Supplementary Table 4). Counts for the other splits and their full candidate pools are given in Supplementary Tables 1 and 4.

## Community and resident similarities track naturalisation and invasive designation

We compared each candidate with a single recipient assemblage and with the most similar resident of that assemblage (Fig. 1c). Community fit ($F$) is the species–community contextual fit index (SCCFI)[8] at the best-matching eligible assemblage. It measures the cosine similarity between the candidate vector and the mean resident vector after removal of the candidate and its verified synonyms. Nearest-resident similarity ($R$) is the largest cosine similarity to an individual resident of that same assemblage.

We examined 8,273,654 eligible species–country pairs across 83 countries, including 46,737 recorded naturalisations. Matching used vegetation plots and GBIF cells within the recipient country. Recorded naturalisations had higher $F$ and $R$ than unlabelled pairs (Fig. 2a–d). For each standard deviation increase in the score, the odds ratio for a naturalisation record was 4.64 (95% CI 4.00–5.39) for $F$ and 3.43 (3.07–3.83) for $R$ (Supplementary Table 5).

Among 11,899 GloNAF-naturalised species, 363 had an invasive designation in GISD. We matched each species to its highest-fit vegetation plot worldwide. Species listed as invasive had higher $F$ and $R$ than other naturalised species (Fig. 2e–h). Odds ratios for invasive designation per standard deviation were 2.61 (95% CI 2.30–2.96) for $F$ and 2.28 (2.00–2.59) for $R$. Both associations remained positive when we averaged similarities across plots or pooled the vegetation reference (Supplementary Note 4, Supplementary Figs. 2 and 3 and Supplementary Table 5).

Across the full catalogue of 99,715 name entries, median $F$ was 0.818 for invasive entries, 0.707 for other naturalised entries and 0.665 for entries in neither register. Median $R$ was 0.788, 0.699 and 0.659, respectively (Fig. 2i,j). The probability that an invasive entry scored above another naturalised entry, with half credit for ties, was 0.718 for $F$ (95% genus-block bootstrap CI 0.691–0.744) and 0.685 for $R$ (0.657–0.713). The proportion in the top catalogue decile was 2.23 times as high among invasive as among other naturalised entries for $F$ (95% CI 1.97–2.49) and 2.30 times as high for $R$ (1.91–2.72). Restricting the invasive group to the 363 entries also in GloNAF gave similar results (Supplementary Tables 5d,e).

When we pooled species–country pairs, PU-AUC for naturalisation was 0.852 for $F$ and 0.841 for $R$ (Fig. 3a,b). For invasive designation we matched species to vegetation plots in the country of assessment. Among 1,396 explicit assessments in 83 countries, 1,306 were invasive and 90 non-invasive. Pooled AUC was 0.633 for $F$ and 0.603 for $R$ (Fig. 3c,d and Supplementary Table 5). Because these pooled comparisons describe only the observed records, we next tested how well rankings transferred to countries excluded from model fitting.

## Prioritising species for naturalisation and invasion screening

We trained a second recommendation model on explicit invasive and non-invasive assessments using the full species and recipient vectors. We compared it with $F$, reverse-ranked $R$, $F - R$, nonlinear models of $F$ or $R$, and linear and nonlinear combinations of $F$ and $R$. We also applied the naturalisation model to the invasion target. All nine approaches used the same eligible candidates and assessments, with the focal species and its synonyms removed from recipient assemblages (Methods, Supplementary Note 5 and Supplementary Tables 6 and 7).

The invasion model achieved a mean within-country AUC of 0.899 (95% CI 0.848–0.942) across the 54 held-out countries with both assessment classes. Mean AUCs were 0.490 for linear $F + R$, 0.478 for nonlinear $F + R$ and 0.389 for the transferred naturalisation model (Supplementary Table 6). Across all 83 countries, the invasion model retrieved 6.1% of eligible known invaders among its first ten candidates (95% CI 3.3–9.7%), compared with 1.6% for nonlinear $F + R$. The paired difference was 4.5 percentage points (95% CI 2.0–7.7, Supplementary Table 8 and Supplementary Figs. 4–6).

Recovery from the full candidate pool depended on list length. At ten candidates the naturalisation model retrieved 4.3% of known invaders. Its difference from the invasion model was uncertain (invasion minus naturalisation, 1.7 percentage points, 95% CI −1.5 to 5.7). At 100 candidates the naturalisation model recovered 23.4% and the invasion model 15.9% (difference −7.5 points, −13.7 to −0.7). AUC compares only explicitly assessed pairs, whereas recovery measures where known invaders fall among all eligible candidates, including unassessed species (Supplementary Tables 6 and 8). Against naturalisation records in the same held-out countries, the naturalisation model achieved a PU-AUC of 0.975 and recovered 14.7% at 100 candidates, compared with 0.874 and 6.3% for $F$ (Supplementary Table 7 and Supplementary Fig. 5).

## Species and recipient queries identify priority regions and candidates

We used *Lantana camara* and Victoria, Australia, to illustrate the two fitted application models (Fig. 4). For each region we mapped the rank percentile of *L. camara* under each model, alongside GloNAF naturalisation records and GISD country-level invasive designations (Fig. 4a). In Victoria, all ten of the highest-ranked candidates for naturalisation had regional naturalisation records (Fig. 4b). The curves show how many known records each model recovered as the list grew (Fig. 4c). Among the same 99,659 candidates, the invasion model prioritised a different set of ten species, none of which had a GISD invasive designation for Australia (Fig. 4d). Because these application lists retain known records, predictive performance is estimated separately by the country-held-out tests (Supplementary Figs. 4–6).

The same representation also retrieves local ecological references. After focal exclusion, *Lantana camara* had $F = 0.746$ in its best-matching Victoria assemblage (calculated across all 16 remaining residents), with *Mirabilis jalapa* as its closest resident match ($R = 0.817$), followed by *Solanum sisymbriifolium* (Fig. 4e); both are recorded as naturalised in Victoria, and *S. sisymbriifolium* is listed as invasive in Australia in GISD. The panel displays ten residents from that same assemblage, linking the focal species to named plants whose ecological associations can be assessed locally.

### Global candidate lists extend the scope of regional assessment

Across 957 regions in 184 countries and territories, we produced ten ranked candidates per target after excluding native and conflicting status records (Supplementary Note 6 and Supplementary Data 5). In 905 regions the two lists shared no entries. Across the complete eligible rankings the median Spearman correlation was 0.220 (Supplementary Fig. 7). In the 478 regions with both vegetation plots and GBIF cells, adding GBIF cells to plots retained a mean of 5.30 of the top ten naturalisation candidates and 2.85 of the top ten invasion candidates (Supplementary Fig. 8).

Of the 9,570 positions in the invasion lists, 3,636 (38.0%) were occupied by plants without a matching naturalisation record in GloNAF or an invasive designation in GISD anywhere. Other GloNAF-naturalised plants occupied 5,179 positions (54.1%) and GISD-listed invaders occupied 755 (7.9%) (Supplementary Fig. 9 and Supplementary Table 9). A species can appear in more than one region. The lists identify species–region combinations for local assessment, including plants absent from both registers.

## Discussion

Recipient vegetation gave the highest PU-AUC across all nine naturalisation comparisons. Adding climate, water-balance and soil predictors improved retrieval in some short lists, including the first ten candidates in the full-geography held-out-species test (Supplementary Table 3). In that test, however, the combined model had a lower overall PU-AUC than the composition model (0.938 versus 0.980). Although these abiotic factors constrain establishment, the results suggest that recipient vegetation retains ecological information not fully captured by regional environmental summaries. Wetlands, forest understoreys and disturbed open ground can occur within the same broad climatic setting yet differ markedly in moisture, light and disturbance.[26,27] Even within forests, canopy structure creates microclimates to which species respond differently.[28,29] Associations learned from plant communities reflect habitat preferences, environmental responses and demographic performance.[8,17,21] A related approach combines satellite-derived environmental embeddings with taxonomic information to model species distributions worldwide.[22] Our species embeddings let us compare a potential colonist with the assemblage as a whole and with individual plants growing there.

Among naturalised species, those listed as invasive were more similar both to the best-matching vegetation plot and to its closest resident (Fig. 2). The pattern persisted when we averaged similarities across plots (Supplementary Fig. 2). The conditions that allow a plant to establish and persist may also favour population growth and spread.[6,7] Close resident matches identify ecological analogues whose presence suggests that comparable requirements can be met locally. Differences in height or resource use may then confer competitive advantages.[30,31] Measuring compatibility for individual species–community combinations[8] extends comparisons of climatic and floristic similarity between donor and recipient regions[12] to observed assemblages. The worldwide search identifies where a species has a close match. It cannot establish that the species invaded that particular assemblage, or that similarity caused its spread.

The naturalisation model recovered more known naturalisations than direct community matching did (Supplementary Fig. 5 and Supplementary Table 7). Much as a recommender draws on other users’ choices,[32] our model uses naturalisation records from other regions to rank candidates according to the recipient region’s vegetation. The complete vectors distinguish species that have similar values of $F$ or $R$ but differ in the habitats and residents with which they occur. This allows information from assessed species to inform rankings for plants with little documented invasion history.

For naturalisation screening, this broader search can help identify candidates for alien dark diversity, the species absent from a region but ecologically capable of establishing there.[33,34] Barriers to arrival can keep plants out of otherwise suitable communities until human transport brings them into contact.[34] New alien records frequently involve species never previously recorded as alien, reflecting the increasing accessibility of new source pools.[35] Online plant trade likewise exposes regions to plants that have not yet naturalised locally.[36] Assessing their compatibility with recipient vegetation could therefore help identify priorities for prevention before local naturalisation occurs. Because propagule supply influences establishment success,[37] combining these rankings with trade and cultivation records could focus surveillance on candidates for which ecological compatibility coincides with a plausible introduction pathway.

For biosecurity programmes, the choice of model can change which plants are investigated first.[5,38] Invasion ecology commonly separates naturalisation and invasion into distinct stages with different drivers.[7] At the macroecological scale, however, invasive plants tend to lie at the upper end of compatibility with recipient vegetation (Fig. 2), which allows the naturalisation model to recover known invaders directly. Across 100 screened candidates, the naturalisation model retrieved more known invaders from the full pool than the model fitted directly to invasion records (23.4% versus 15.9%), although the difference at ten candidates was uncertain. Models trained on explicit invasive designations performed best when separating assessed invasive and non-invasive species within a country (mean AUC of 0.899), yet sparse and uneven assessment records limit how reliably they extrapolate across nearly 100,000 unassessed taxa. Choice of model therefore depends on the screening task: naturalisation rankings are better suited to broad horizon scanning, whereas invasion rankings are more informative when prioritising among previously assessed or narrowly defined candidates. The priority maps and resident matches for *Lantana camara* illustrate how these rankings can be evaluated against local habitats and floristic knowledge (Fig. 4).

Such observational constraints are evident in the underlying registers, where only 90 of 1,396 country assessments classified a species as non-invasive and unlabelled taxa may be unassessed, unrecorded or absent. Uneven survey effort, propagule supply and assessment bias can all shape the resulting rankings, and changing the source of recipient vegetation altered shortlists even where overall rank correlations remained high (Supplementary Fig. 8). Because these analyses are retrospective comparisons of recorded outcomes, model scores provide relative priorities rather than probabilities of future introduction, transition from naturalisation to invasion or ecological impact.

Co-occurrence alone cannot resolve the ecological mechanisms underlying these associations,[16] because competition, natural enemies and mutualisms vary with local conditions and disturbance history.[13,14,39] In addition, $F$ and $R$ are derived from the same assemblage and are strongly correlated; their separate associations provide complementary descriptions of a match, but cannot isolate the independent effects of whole communities and individual residents.

Because resident diversity and ecological strategies can influence invasion resistance,[40–42] recalculating community fit after adding or removing resident species could help identify assemblages for restoration trials. Repeated surveys or field experiments could then test whether species that move up the ranking are more likely to establish and spread.

# Methods

## Species embedding corpus

Species embeddings were trained on plant co-occurrence in an integrated corpus combining sPlotOpen vegetation plots,[23] Forest Inventory and Analysis plots,[43] National Ecological Observatory Network plots[44] and cleaned GBIF occurrence records aggregated to H3 resolution-6 cells (mean hexagon edge length approximately 3.7 km). For the plot-based sources, a corpus context was the species list of one vegetation plot. For GBIF, it was the species list of one occurrence cell. Only presences were used. The corpus contained 800,010 forest-inventory plots, 565,888 cleaned GBIF occurrence cells, 94,946 standardised vegetation plots and 13,949 observatory plots, for 1,474,793 contexts in total.

GBIF records were filtered by coordinate uncertainty, basis of record and issue flags, deduplicated, and screened for geographic outliers in Python. Capital, centroid and institutional coordinates were flagged with CoordinateCleaner.[45] Taxon names from the four sources were matched against the GBIF Backbone Taxonomy.[46] Names with fewer than three occurrences in the merged corpus were pooled into genus-level placeholder tokens. The final vocabulary comprised 99,715 species-name entries and 7,322 genus-level placeholders, spanning 12,594 genera and 866 families. Species-name entries are the indexed names in the model vocabulary. Verified synonyms were linked for outcome matching and focal exclusion (Supplementary Note 1).

## Species embeddings

The approach adapts the distributional hypothesis, which characterises entities through their contexts of occurrence.[18] Using a hierarchical parameterisation similar to recent taxonomic embedding models,[22] we represented each species as a 128-dimensional vector formed by the $L_2$-normalised sum of family, genus and species-specific components. Family and genus tables were initialised from a normal distribution with mean zero and standard deviation 0.1, and species residuals were initialised at zero. A rarity-weighted penalty, proportional to the inverse square root of occurrence count, shrank poorly observed species towards their family and genus components, while allowing well-observed species to depart from them. Penalty coefficients were 0.01 for species residuals and 0.001 for genus norms.

$$e_s = norm(e_{family(s)} + e_{genus(s)} + r_s)$$

Training used masked-member prediction. A permutation-invariant Set Transformer[47] encoded each training context into a 64-dimensional variational summary, using two induced set-attention blocks, 16 inducing points, 4 attention heads, pooling by multihead attention and a Kullback–Leibler penalty weight of $10^{-3}$. Fifteen per cent of species tokens, with at least one token per context, were masked and predicted with sampled softmax against 4,096 negative species drawn from the vocabulary. Cosine logits were multiplied by 14 (inverse temperature). Models were optimised with AdamW (learning rate $10^{-3}$, batch size 64) for 10 epochs. Contexts with fewer than three distinct species entries were excluded, leaving 1,123,099 contexts for training.

## Geographic units and recipient records

GloNAF countries and subnational regions defined the spatial resolution of naturalisation records. Region identifiers were linked to the supplied GloNAF polygons and geographic crosswalk. Records available only at country level were kept separate from subnational labels. 2,766 records that could not be assigned to a particular subnational region were excluded from the regional benchmark. Country-level establishment and invasive assessments retained their original resolution in the application annotations.

The global vegetation archive used for species-level invasion comparisons contained 822,947 plots with a non-zero community embedding before focal exclusion. Country membership was resolved for 819,399 plots using region identifiers, metadata and coordinate checks against country polygons with a 20-km boundary margin. The remaining 3,548 plots were available for global matching. Country-level naturalisation comparisons and candidate screening incorporated vegetation plots and GBIF cells. Supplementary Table 1 distinguishes these analysis populations.

For global application, GloNAF boundaries were retained where available and country-level boundaries were used elsewhere. Vegetation plots and occurrence cells were assigned to these polygons. Regions required at least one usable GBIF cell for this application, giving 957 regions in 184 countries and territories, including 952 GloNAF regions and five country-boundary fallbacks. The vegetation-only and expanded-source comparison used the same 478 regions with both sources available.

## Focal exclusion and community embedding

For each evaluated candidate, we independently removed that species and all members of its verified synonym group from each recipient assemblage. We then averaged the stored vectors of the remaining residents and normalised the result. An assemblage required at least two other resident entries and a non-zero mean vector. Recipient evaluations required at least 20 valid assemblages for that candidate. Each new query started from the original resident lists, so removal of one candidate did not remove other candidates from subsequent queries. The candidate’s own pretrained species vector remained the query input.

Recommendation inputs followed the fitted models’ original centroid construction. Raw resident-vector means were grouped with MiniBatchKMeans into up to 64 centroids, and the centroids were normalised after clustering. Candidate-specific removal preceded this reconstruction. For the environmental comparison, all three models used the same plots with complete abiotic predictors and applied the same focal-exclusion and support requirements. The species vectors, species-level environmental summaries, trained model weights and outcome partitions were held fixed during this evaluation (Supplementary Notes 2 and 3).

## Naturalisation ranking and evaluation

For each recipient, we divided the dot products of each candidate vector $s$ with the community centroids by a learned temperature. A softmax function converted these scores into weights. The weighted mean of the centroids gave a recipient vector $r$. The model input was the concatenation $[s, r, s - r, s \times r]$, where multiplication was elementwise. A ranking network was fitted by Bayesian personalised ranking to recorded naturalisations and sampled unrecorded species–region pairs.[48] Networks used 512 hidden units, two or three hidden layers and dropout 0.15. AdamW optimisation used weight decay $10^{-5}$ and a one-cycle learning-rate schedule with a maximum of 0.001, for up to 60 epochs. Network depth and the stopping point were selected by validation performance measured as normalised discounted cumulative gain (NDCG) at 50 candidates, with the best checkpoint restored.

We evaluated three outcome partitions. Random list completion withheld part of each recipient’s recorded naturalised flora. Held-out-region evaluation withheld complete regions. Held-out-species evaluation withheld all positive naturalisation records of test species, whose pretrained vectors remained available. The training sampler drew unrecorded contrasts from the embedding vocabulary. Evaluation used all eligible named entries, removed recipient-specific training positives and, in the held-out-species split, excluded species with naturalisation records in the training partition from the comparison pool.

Three geographic tiers separated model-label withholding from geographic coverage of embedding training. Tier 1 used full-corpus embeddings and the full evaluation geography. Tier 2 evaluated the 92 reserved five-degree cells using full-corpus embeddings. Tier 3 used embeddings trained after removing presence records inside the reserved cells and evaluated the same geographic subset. The comparison on sPlotOpen plots with complete environmental data covered 170 regions in tier 1 and 60 in tiers 2 and 3 before split-specific restrictions. The broader comparison using vegetation plots and GBIF cells covered 633 and 187 regions, respectively. Realised candidate and positive counts are given in Supplementary Tables 1, 3 and 4.

Naturalisation PU-AUC compared recorded positives with eligible unrecorded candidates within each recipient, giving half credit to ties. We first averaged recipient metrics within countries and then weighted countries equally. Confidence intervals used 2,000 country-block bootstrap samples. Full-pool retrieval was measured as the fraction of eligible known positives recovered at a specified number of candidates, with expected recovery for tied ranks (Supplementary Note 3).

## Abiotic predictors

The abiotic baseline used the same outcome partitions, recipient plots and evaluation candidates as the composition-based model. Its 36 predictors comprised 18 climate and water-balance variables from TerraClimate,[49] matched to plot survey year, and 18 soil measurements or depth contrasts from SoilGrids.[50] For each species, environmental means and standard deviations were calculated across its recorded plots. Each recipient was represented by five quantiles, from 0.1 to 0.9, for every variable. Recipient quantiles were standardised using the species-specific mean and standard deviation. For each variable, the network used the mean, minimum and maximum absolute standardised contrast and the fraction of quantiles within two standard deviations. Minimum and mean multivariate Euclidean distances across quantiles yielded 146 derived features. Finite species summaries were required in all three feature arms. Missing environments were excluded. The variables and fixed-input comparison are detailed in Supplementary Note 2 and Supplementary Table 2.

## Outcome records and ecological similarities

Naturalisation records came from GloNAF,[24] and invasive designations came from the plant records in GISD version 1.4, released on 17 March 2020. The global species-level comparison classified a naturalised species as invasive when GISD contained an invasive designation in at least one location. Country-level invasion analyses distinguished explicit alien-invasive from explicit alien-non-invasive assessments. Naturalisation analyses compared recorded naturalisations with unlabelled eligible candidates. Country-level screening and the global application excluded native and conflicting establishment records. The regional naturalisation benchmark used its named input-supported catalogue and outcome-partition exclusions, as detailed in Supplementary Note 3.

Let $e$ denote a normalised species vector and $c$ the normalised mean of the stored resident vectors in an assemblage after removing focal species $s$ and its verified synonyms. Within each search area we selected the eligible assemblage $p^*$ with the highest focal–community cosine. $F$ is the SCCFI[8] at this assemblage. For $R$, $j$ ranges over its remaining residents.

$$p^* = argmax_p \, cos(e_s, c_{p,-s})$$

$$F = cos(e_s, c_{p*,-s})$$

$$R = max_j \, cos(e_s, e_j)$$

For naturalisation (Figs. 2a–d and 3a,b) we matched candidates to vegetation plots and GBIF cells in each of 83 countries, using one candidate set per country. The 8,273,654 eligible pairs included 46,737 recorded positives. For Fig. 2e–h we searched the global vegetation archive for 11,899 naturalised species, of which 363 had invasive records. For Fig. 3c,d we searched vegetation plots within the assessment country for 1,306 invasive and 90 explicitly non-invasive records across 83 countries.

For Fig. 2i,j we extended the global vegetation comparison to 99,715 name entries. Both scores use the same selected assemblage for a given candidate. Worldwide register membership defined three mutually exclusive groups. Of 399 entries designated invasive by GISD, 363 also occurred in GloNAF and 36 did not. A further 11,539 entries were naturalised in GloNAF without an invasive designation in GISD, and 87,777 were in neither register. Verified synonym matching added three GloNAF-labelled names to the original 11,899-species cohort, giving 11,902 GloNAF-labelled entries. Linked names retain their separate stored vectors.

Separate unpenalised logistic regressions related each recorded outcome to one standardised indicator. Figure 2b,d,f,h shows 15 quantile bins with ties kept together. Intervals for naturalisation bins used 2,000 country-block resamples. Regression intervals used country-clustered covariance with the CR1 finite-sample correction and a $t$ distribution with 82 degrees of freedom. Invasive designation bins used Wilson intervals and logistic fits used model-based Wald intervals. Figure 3 shows differences from the cohort-wide recorded proportion across five quantile bins with Wilson intervals. We estimated pooled raw-score AUC intervals with 2,000 country-block bootstrap samples. All intervals are 95%.

Full-catalogue distributions used every entry in each group. We truncated Gaussian kernel densities with Scott’s bandwidth to each group’s observed range and used the same density-to-width scale within each indicator. Medians and interquartile ranges summarised each distribution.

We quantified the $F$ and $R$ contrasts using the probability of superiority, $A = \Pr(X_I > X_N) + 0.5 \Pr(X_I = X_N)$, and Cliff’s delta, $2A - 1$.[51] Here $X_I$ and $X_N$ are scores of invasive and other naturalised entries. We also compared the proportions of each group in the highest-scoring decile of all 99,715 entries, using descending average ranks for ties. Supplementary Fig. 10 shows this comparison and sensitivity to 1%, 5% and 20% cutoffs. Marginal 95% intervals were estimated from 5,000 joint genus-block bootstrap resamples, retaining all entries of sampled genera and sharing each draw across groups and indicators. The same resamples supported a GloNAF-restricted comparison, holding scores, catalogue ranks and cutoffs fixed. Genus was defined by the first token of each name. These exploratory estimates are conditional on the learned representation (Supplementary Note 4 and Supplementary Tables 5d,e).

We repeated the global comparison of 11,899 species using two alternative summaries. First, we averaged the focal–community cosine and the largest focal–resident cosine separately across eligible plots. Second, we compared the focal vector with the normalised mean of eligible plot vectors and with its closest resident in the union of their resident species (Supplementary Note 4 and Supplementary Figs. 2 and 3).

## Country-held-out recommendation models

Country-held-out evaluation used five outer folds repeated with seeds 0, 101 and 202. Entire countries were excluded from fitting and internal model selection. The naturalisation model used GloNAF records, the same vector-based architecture and 60-epoch fitting schedule as its application model, with outcome records from the test countries withheld. The invasion model used the 1,396 explicit assessments and the same species–recipient feature construction. Within-country ranking loss was combined with equal-country, class-balanced binary cross-entropy at weight 0.25. Inner country cross-validation selected hidden width, training duration and weight decay (Supplementary Note 5, Supplementary Table 2).

Predictions from the fitted outer-fold models were computed using focal-excluded recipient assemblages. Models were trained on vegetation-plot summaries and evaluated across vegetation plots and GBIF cells. The seven indicator comparators were $F$, $-R$, $F - R$, nonlinear $F$, nonlinear $R$, linear $F + R$ and nonlinear $F + R$. The fitted indicator controls were estimated within the original country partitions using the same single-assemblage $F$ and $R$ definitions. The ninth method applied the country-held-out naturalisation recommendation model to the invasion target, and these naturalisation scores were also evaluated against naturalisation records in the same test countries.

Within each country, invasion AUC used only explicitly invasive and non-invasive assessments. Full-pool recall used all eligible named candidates and measured recovery of eligible known positives. We averaged the three repeats within countries and then weighted countries equally. AUC used 54 countries containing both assessment classes, and recall used all 83 countries with eligible positives. Confidence intervals and paired method differences used 2,000 country-bootstrap samples, conditional on fitted models. Naturalisation evaluation used the same country scheme and compared the held-out recommendation model with $F$ (Supplementary Tables 6–8).

## Global application and worked example

Global application used the naturalisation model fitted to all available GloNAF training records and the invasion model fitted to all 1,396 explicit assessments. Both scored the 99,715 named vocabulary entries using recipient summaries of vegetation plots and GBIF cells. Application lists excluded taxa flagged as native or with conflicting establishment records while retaining known naturalisation and invasion records. Status annotations used verified synonym links and maintained country-level GISD resolution. Ties were ordered alphabetically by taxon name when generating lists of ten candidates; model scores express relative ranking priority.

For *Lantana camara*, the maps show its rank percentile within each region’s eligible candidate pool under both targets. Victoria lists and cumulative recovery curves use the same fitted application models. Figure 4e identifies the residents of the single best-matching assemblage after focal exclusion and reports $F$ from all its remaining residents. Application maps, lists, recovery curves and source comparisons describe these fitted-model queries. Predictive performance is estimated by the separate held-out analyses. Register composition counts positions in the 957 regional lists, using worldwide GloNAF and GISD membership with invasive designation taking precedence.

### Statistics and software

Analyses were conducted in Python using NumPy, pandas, SciPy, statsmodels, scikit-learn and PyTorch, with CoordinateCleaner run in R. We report two-sided 95% confidence intervals, with bootstrap intervals calculated from the percentiles of the resampled estimates conditional on the fitted models.

## Data availability

The source datasets are available from sPlotOpen,[23] the Forest Inventory and Analysis programme (https://research.fs.usda.gov/programs/fia), the National Ecological Observatory Network (https://data.neonscience.org/), GBIF (https://www.gbif.org/), GloNAF,[24] GISD version 1.4 (https://ipt.gbif.org/resource?r=gisd&v=1.4), TerraClimate[49] and SoilGrids.[50] Supplementary Data 1–6 provide analysis summaries, catalogue scores, bootstrap results and regional lists, and Source Data accompany all quantitative figures. Supporting data, including the prepared corpus, species vectors and fitted ranking models, will be made publicly available via an accompanying website upon publication, subject to the terms of the original data providers, and are available from the corresponding author on reasonable request prior to publication. All species vectors, fitted ranking models and analysis scripts required to reproduce the reported results are preserved, although the original embedding-training logs and intermediate encoder states were not retained.

## Code availability

The analysis code covering corpus preparation, species-vector training, model fitting, candidate-specific evaluation, statistical analysis and figure generation, together with a worked example and environment specifications, is publicly available on GitHub at https://github.com/Schimasuperbra/eco-context-rec.

## Funding

This work was supported by the China Scholarship Council (CSC) [grant number 202104910033] and the Leverhulme Trust Research Project Grant [grant number RPG-2024-076 ‘SABER’].

# Figures

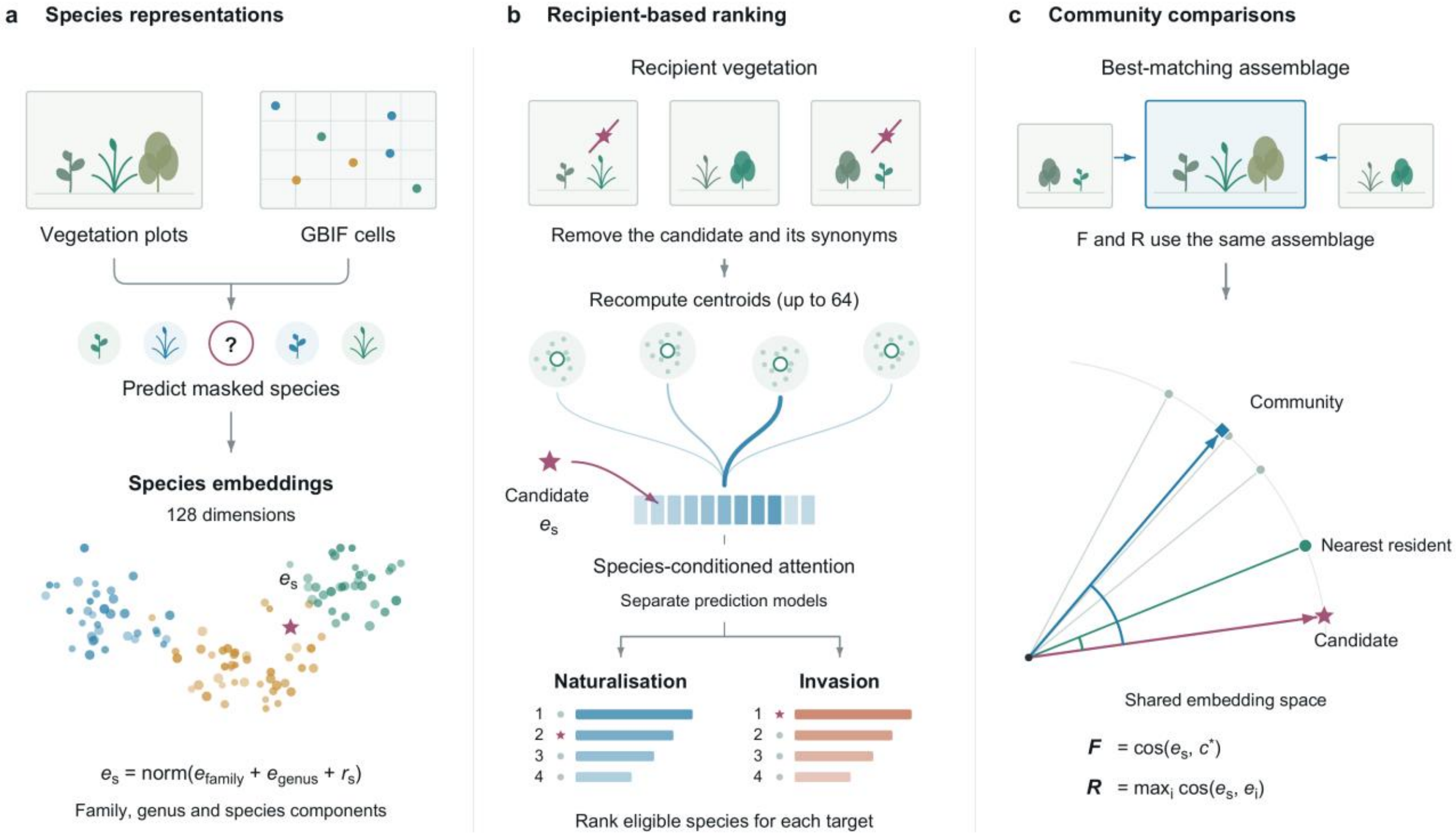

**Fig. 1 | A shared representation of species and recipient vegetation. a,** Masked-member prediction learns 128-dimensional species vectors from vegetation plots and GBIF occurrence cells. Each vector combines family, genus and species-specific components. The embedding scatter is illustrative. **b,** For evaluation, each query removes the candidate and its verified synonyms before constructing community means and up to 64 centroids. Attention weights depend on the candidate. Separate models rank candidates for naturalisation and invasive designation. Evaluation requires at least two other residents per assemblage and at least 20 eligible assemblages per recipient. Application rankings use summaries of observed vegetation. **c,** Community fit ($F$) compares the candidate with the best-matching eligible assemblage. Nearest-resident similarity ($R$) compares it with its closest resident in that same assemblage. The angles illustrate the cosine comparisons.

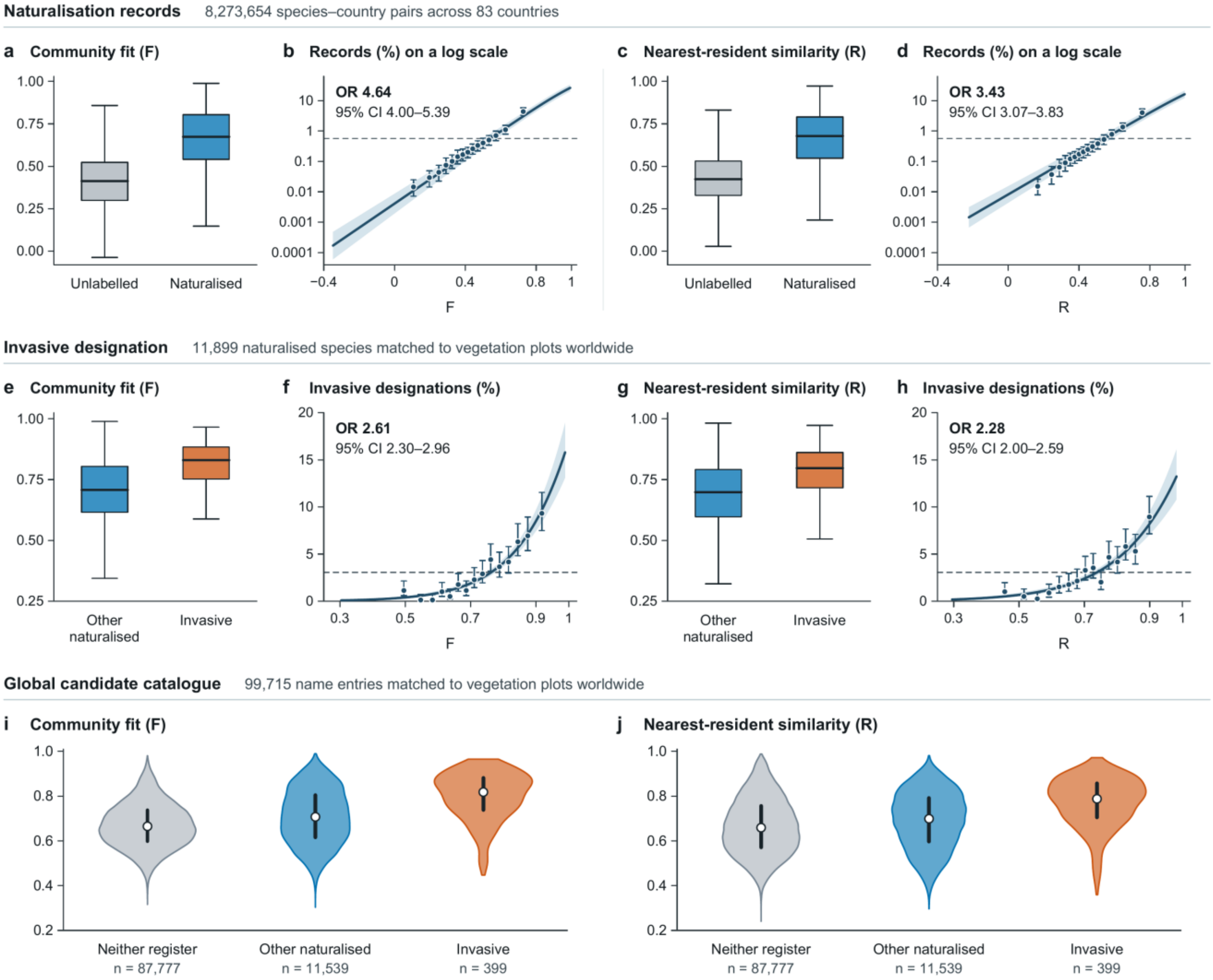

**Fig. 2 | Community fit and nearest-resident similarity by recorded status. a–d,** Naturalisation records for 8,273,654 eligible species–country pairs across 83 countries, including 46,737 positives. Matching uses within-country vegetation plots and GBIF cells. **e–h,** Invasive designations among 11,899 naturalised species, including 363 with invasive records, matched to a global archive of 822,947 plots. Panels **b,d** use logarithmic percentage axes. Boxes span the interquartile range (IQR), centre lines mark medians and whiskers extend to observations within 1.5 IQRs of the box. Outlying points are omitted. Points show proportions in 15 quantile bins with ties retained. Solid curves show separate logistic fits, dashed lines the cohort proportion and odds ratios (ORs) the change per standard deviation. Bars, ribbons and OR intervals show 95% confidence intervals. Naturalisation bins use 2,000 country-block resamples and fits use country-clustered CR1 estimates with 82 degrees of freedom. Invasion bins use Wilson intervals and fits use Wald intervals. **i,j,** Distributions across all 99,715 name entries. GISD invasive status takes precedence over GloNAF naturalisation. Linked names retain separate vectors. Violin widths show Gaussian densities on a common scale per indicator, truncated to observed ranges. White points and black bars mark medians and IQRs.

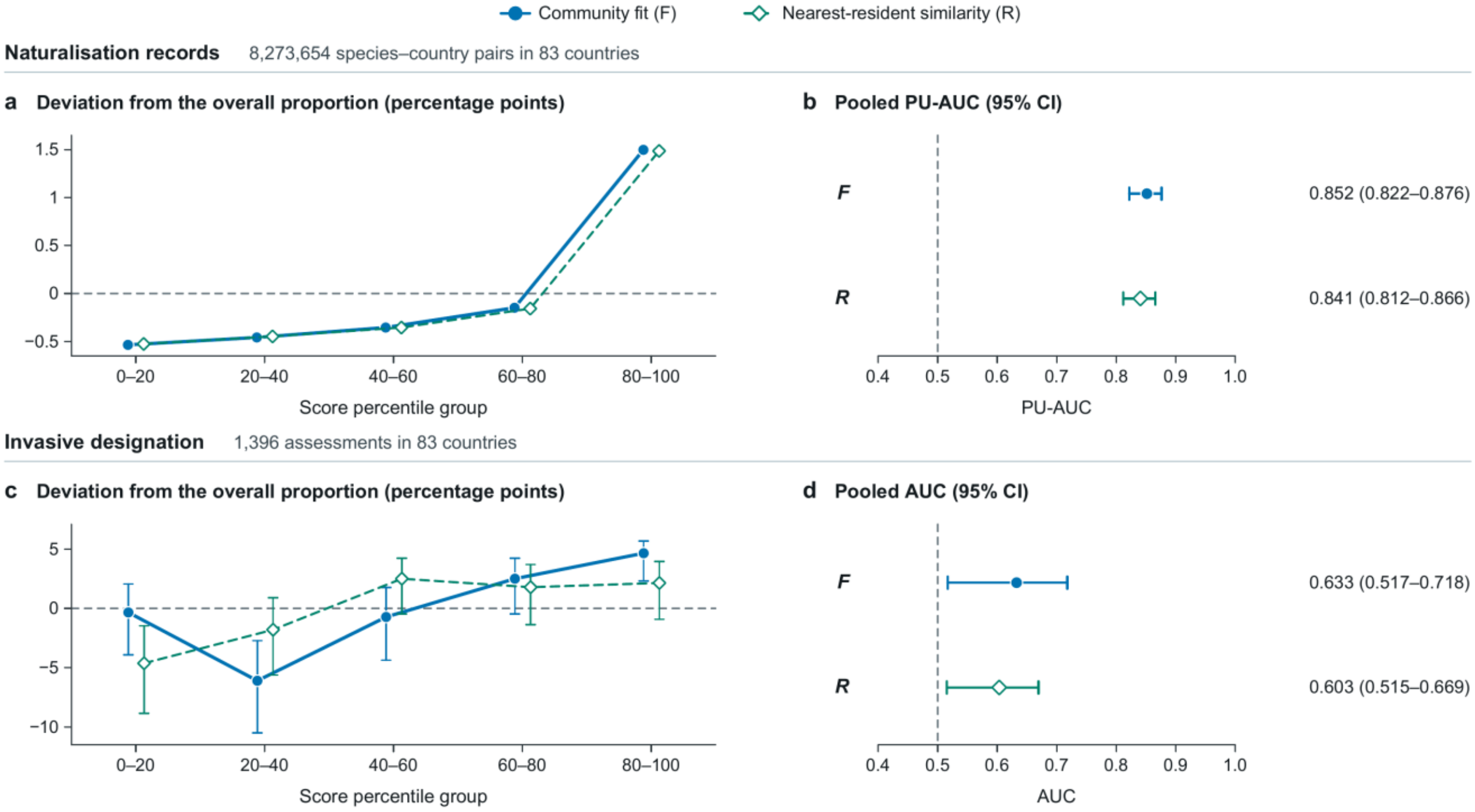

**Fig. 3 | Country-level associations of the two ecological scores.** **a,b,** Naturalisation records for the 8,273,654 species–country pairs in Fig. 2a–d. **c,d,** Explicit invasion assessments for 1,306 invasive and 90 non-invasive pairs matched to vegetation plots within the assessment country. Each cohort covers 83 countries. **a,c,** Points show the difference between each score quintile’s recorded proportion and the cohort proportion (percentage points). Bars show Wilson 95% intervals shifted by the fixed overall proportion. Paired points are offset horizontally for visibility. Lines connect adjacent groups. **b,d,** Pooled raw-score AUC with 95% intervals from 2,000 country-block resamples. The dashed line marks 0.5. Naturalisation uses a positive–unlabelled comparison (PU-AUC). $F$ and $R$ use the same best-matching assemblage after focal exclusion. These pooled comparisons describe associations in the observed cohorts. Supplementary Figs. 4–6 report held-out retrieval.

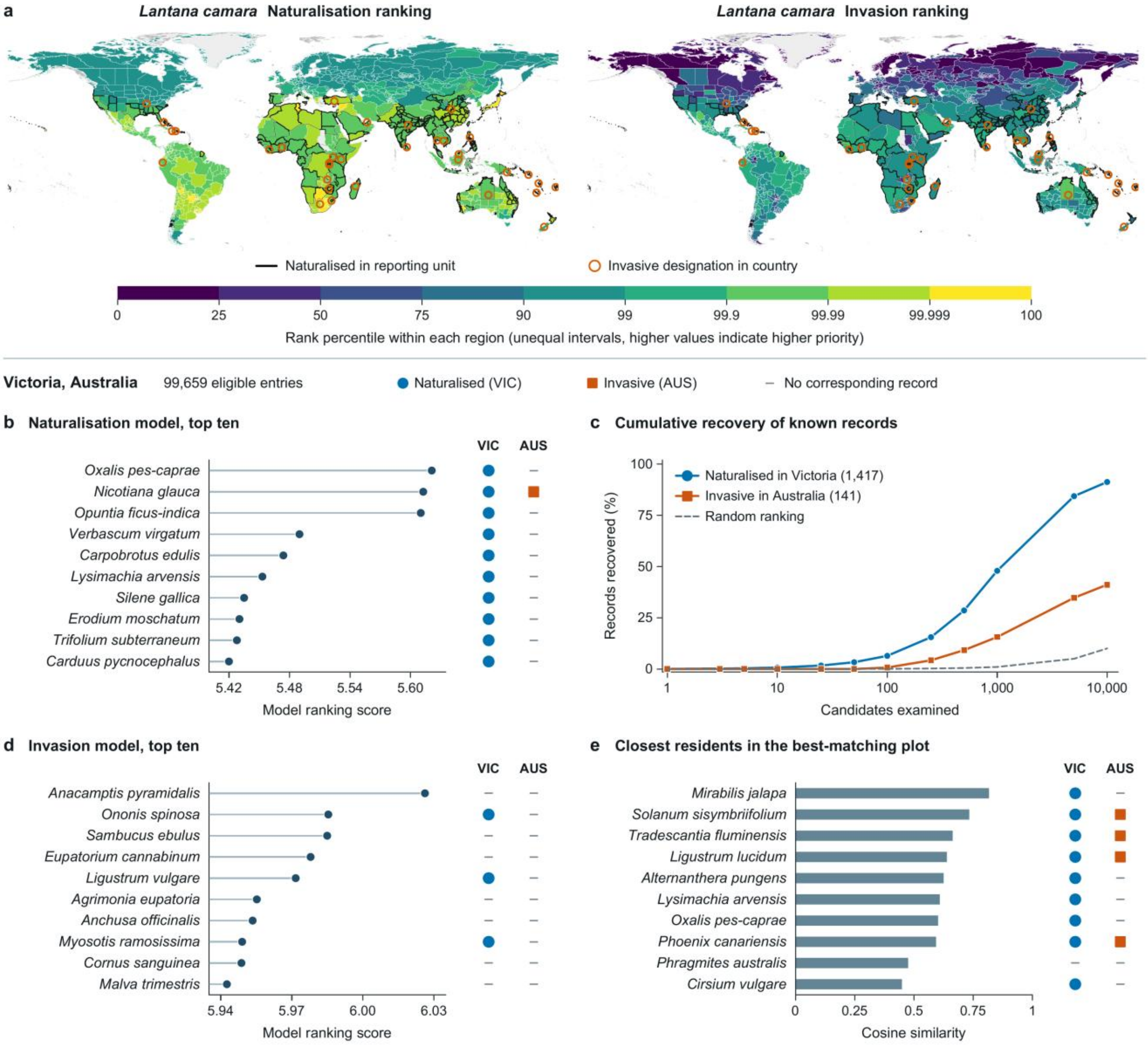

**Fig. 4 | Species and regional queries for naturalisation and invasion screening.** **a,** Rank percentiles of *Lantana camara* within eligible regional pools. Equal colour widths span unequal percentile intervals. Black outlines mark GloNAF naturalisations and orange circles mark GISD invasive designations at country level. **b,** Top ten candidates for naturalisation in Victoria, Australia. **c,** Recovery of known records among 99,659 eligible entries in Victoria. The dashed line shows expected recovery under random ordering. **d,** Top ten candidates for invasive designation. The ranking scores in **b** and **d** use different model-specific scales. **e,** The ten residents most similar to *L. camara* in its best-matching assemblage. All 16 remaining residents define $F = 0.746$. *Mirabilis jalapa* gives $R = 0.817$. In **b,d,e**, blue circles mark naturalisation in Victoria (VIC), orange squares mark invasive designation in Australia (AUS) and dashes indicate no corresponding record. The application rankings retain known outcomes. Held-out tests estimate predictive performance separately.

# Supplementary Information

*Recipient vegetation predicts plant naturalisation and informs invasion screening*

Peng Sun and Philip B. Holden

This Supplementary Information comprises six notes detailing the study populations, modelling framework, validation protocols, ecological comparisons, country-level screening and regional applications, together with ten supplementary figures, nine supplementary tables and an overview of the Supplementary Data.

## Contents

Source Data accompany all quantitative main and supplementary figures; the six Supplementary Data groups are summarised at the end of this document.

### Supplementary Note 1

## Data populations, names and geographic coverage

The embedding corpus contained 23,129,273 plant presences in 1,474,793 assemblages. The four sources contributed 800,010 Forest Inventory and Analysis (FIA) plots, 565,888 Global Biodiversity Information Facility (GBIF) occurrence cells, 94,946 sPlotOpen plots and 13,949 National Ecological Observatory Network (NEON) plots. Of these, 1,123,099 assemblages contained at least three distinct entries and entered embedding training. The 107,037 vocabulary entries comprised 99,715 species names and 7,322 genus-level placeholders, spanning 12,594 genera and 866 families. Genus placeholders represented names with fewer than three occurrences. Only the indexed species names entered the screening catalogue.

Names were linked to the GBIF Backbone Taxonomy during corpus preparation. For status assignment and focal removal, verified synonym groups connected indexed names to the Global Naturalized Alien Flora database (GloNAF), the Global Invasive Species Database (GISD) and checked floristic records. Removing a query removed all verified members of its synonym group from the recipient species list. The candidate itself retained its stored species vector and its place in the evaluation pool. Country-level status annotations were kept at country resolution. In the country-level screening and global application, a native or conflicting establishment flag made a candidate ineligible for the corresponding recipient. An unresolved origin required local verification. GBIF preparation retained species-level plant presences, excluded coordinate uncertainty above 5,000 m, and aggregated records within H3 resolution-6 cells. CoordinateCleaner screened centroids, capitals and institutions at radii of 1, 10 and 0.1 km, respectively. Python applied the land mask and, for species with at least seven records, flagged distances from the median coordinate exceeding the median distance plus five scaled median absolute deviations (scale factor 1.4826).

The global vegetation reference contained 822,947 plots with non-zero community representations before query-specific exclusion. Country assignment combined region codes, plot metadata and coordinate checks. Of these plots, 819,399 received a resolved country assignment and 3,548 were retained for global searches only. For every query, eligible assemblages contained at least two remaining residents. Regional and country evaluations required at least 20 eligible assemblages after removal. The environmental comparison additionally required complete covariates on the same plots across all feature arms.

Main-text Fig. 2a–d covers 8,273,654 eligible species–country pairs across 83 countries, with 46,737 recorded naturalisations. Matching uses within-country vegetation plots and GBIF cells. Panels e–h compare 11,899 naturalised species, including 363 with an invasive designation anywhere, against global vegetation plots. Panels i and j extend the same global search to 99,715 name entries. The mutually exclusive groups comprise 87,777 entries in neither register, 11,539 other GloNAF-naturalised entries and 399 GISD-invasive entries. Of the 399, 363 also occur in GloNAF and 36 fall outside it. Three additional synonym-linked names bring the GloNAF-labelled total to 11,902. Main-text Fig. 3 uses the same naturalisation population. Its invasion analysis uses 1,306 invasive and 90 explicitly non-invasive assessments in 83 countries and searches vegetation plots within the assessment country (Supplementary Table 1).

The regional benchmark excluded country-only GloNAF records that could not be assigned to a subnational region. Before focal exclusion, the broader test covered 1,164,221 assemblages in 633 regions, including 363,169 GBIF cells. In 291 regions GBIF cells supplied all assemblages. The matched environmental comparison used 53,372 sPlotOpen plots in 170 regions. The reserved geography retained 187 and 60 regions, respectively, before split-specific restrictions. Separately, global application covered 957 regions in 184 countries and territories, including 952 GloNAF regions and five country-boundary fallbacks. Each had at least one usable GBIF cell and 478 also had vegetation plots.

**Supplementary Note 2**

# Species representations, recipient inputs and abiotic predictors

## Training and recipient representation

The embedding model represented each species as the normalised sum of family, genus and species-specific vectors. Its 128-dimensional coordinates were learned through masked-member prediction, using a Set Transformer encoder with two induced set-attention blocks, 16 inducing points, four attention heads and a 64-dimensional variational summary. A rarity-weighted penalty shrank species residuals in proportion to the inverse square root of occurrence count. Family and genus vectors were initialised from a normal distribution with standard deviation 0.1, and species residuals began at zero. The species-residual, genus-norm and variational penalties were 0.01, 0.001 and 0.001.

Training masked 15% of members, with at least one masked member per assemblage, and used sampled softmax with 4,096 negative entries. The cosine-logit multiplier was 14. AdamW used learning rate 0.001 and batch size 64 for ten epochs. Training contexts required at least three distinct species entries. Only the subsequent prediction models used naturalisation and invasive-status labels. Supplementary Table 2 lists the model settings.

For a query species $s$, each recipient assemblage was reconstructed after removing $s$ and its verified synonyms. We averaged the stored unit-length vectors of the remaining residents. For community fit ($F$) and nearest-resident similarity ($R$), this mean was normalised before calculating its cosine with the normalised query vector. In the recommendation models, raw means were grouped into up to 64 clusters with MiniBatchKMeans, and the resulting centroids were normalised. Clustering used a fixed seed. The recipient representation was rebuilt separately for each query. Removing one query left the inputs for all other queries unchanged.

The naturalisation model used attention conditioned on the species vector to combine recipient centroids. With species vector $s$ and recipient vector $r$, its inputs were $[s, r, s - r, s \times r]$. The regional models had 512 hidden units, two or three hidden layers and dropout 0.15. They were trained by Bayesian personalised ranking (BPR), with AdamW weight decay $10^{-5}$, a one-cycle learning-rate schedule peaking at 0.001 and a maximum of 60 epochs. Internal validation selected network depth and the checkpoint by normalised discounted cumulative gain (NDCG) at 50 candidates. The country-held-out naturalisation models used three hidden layers, 60 epochs and batches of 512. The application naturalisation model used the same architecture and 60-epoch schedule and was fitted to 97,745 naturalisation pairs from 247 labelled regions.

## Environmental predictors and matched inputs

The 18 climate and water-balance predictors were mean annual temperature, annual precipitation, maximum temperature of the warmest month, minimum temperature of the coldest month, precipitation seasonality, precipitation of the driest month, growing degree days above 5 °C, actual evapotranspiration, climatic water deficit, potential evapotranspiration, runoff, soil moisture, solar radiation, snow water equivalent, vapour pressure, vapour pressure deficit, wind speed and the Palmer drought severity index. TerraClimate supplied these variables. SoilGrids supplied pH in water, organic carbon, total nitrogen, cation exchange capacity, clay content and sand content at 0–5 cm and 5–15 cm, plus the six surface-minus-subsurface differences. Plot identifiers and observation year were excluded from the predictor vector.

Species environmental means and standard deviations required at least three plots with complete covariates. In the reserved geographic tiers, these species summaries used plots outside the reserved cells, while recipient summaries used plots inside them. Five recipient quantiles (0.1, 0.3, 0.5, 0.7 and 0.9) were standardised by the species mean and standard deviation. For each variable we calculated the minimum, mean and maximum absolute standardised contrast and the fraction of quantiles within two standard deviations. Two multivariate distance features yielded 146 inputs in total.

For the matched evaluation, complete environmental plots defined the shared recipient support. Species with missing environmental summaries were removed from every feature arm. The composition model used the same retained recipient plots as the abiotic and combined models, followed by the same query-specific removal and support requirements. Pretrained species vectors and species environmental summaries retained their original training sources. Thus the comparison matches recipient inputs, labels and evaluation candidates. The underlying observations used to learn the two species representations follow their respective training procedures.

**Supplementary Note 3**

## Naturalisation validation and full candidate evaluation

Random list completion withheld a subset of naturalisation records within each region. Held-out-region evaluation withheld complete regions from ranking-model fitting. Held-out-species evaluation withheld all positive naturalisation records of each test species and evaluated against species without positive records in the training partition. Pretrained vectors remained available for test species. The original negative sampler drew unrecorded contrasts from the embedding vocabulary, so the held-out-species task specifically measures transfer of positive naturalisation labels.

Tier 1 used full-corpus embeddings and the full supported geography. Tier 2 retained full-corpus embeddings but evaluated only the reserved five-degree cells. Tier 3 evaluated the same geography using embeddings trained after removing 2,639,666 of the 23,129,273 presences. This exclusion applied to individual records; in 638 GBIF cells spanning a boundary, only records outside the reserved area remained in the training corpus. This design separates geographic coverage of representation training from the withholding of naturalisation outcomes. All reported comparisons use focal-excluded predictions from the corresponding trained models.

Regional benchmark candidate sets began with named entries having valid required inputs. Recipient-specific training positives were removed, and the held-out-species comparison additionally removed species with positive naturalisation records elsewhere in the training partition. Each candidate had to retain at least 20 valid recipient assemblages after focal exclusion. This regional benchmark used the named input-supported catalogue as its unlabelled reference, without the recipient-specific native/conflict screening applied to country assessment and application lists. Models compared within a tier and split shared the same eligible candidates and known positives. Supplementary Table 1 summarises realised candidate counts. Supplementary Tables 3 and 4 report the matched environmental and full-archive results.

Within each recipient, the positive–unlabelled area under the receiver operating characteristic curve (PU-AUC) is the probability that a recorded naturalisation receives a higher score than an eligible candidate lacking a naturalisation record, with half credit for tied scores. Recipient values were averaged within countries, and countries received equal weight. Recall at $k$ is the fraction of eligible known positives retrieved in the first $k$ positions. NDCG additionally discounts each retrieved positive by $\log_2(\text{rank} + 1)$ and divides by the ideal ordering. Ties use expected retrieval under random ordering within the tied group. Confidence intervals are percentiles from 2,000 country-block bootstrap samples. The reported intervals describe variation among countries conditional on the fitted models.

The shared-input evaluation retains the fitted model weights, selected hyperparameters, label partitions and species-level representations. It reconstructs the evaluation communities for each focal species. The three feature arms can therefore be compared under the same recipient information and eligibility rules. Composition had the highest PU-AUC in all nine tier-by-split comparisons.

**Supplementary Note 4**

## Ecological associations and alternative community summaries

### Definitions and group comparisons

For each query, community fit ($F$) is the highest cosine similarity to an eligible assemblage after focal exclusion. Nearest-resident similarity ($R$) is the maximum query-to-resident cosine in that same assemblage. We use both definitions in the main figures, indicator predictors, country screening and resident comparisons. We match naturalisation records to contexts within each country, global invasion records to vegetation plots worldwide and country invasion assessments to plots within the assessment country.

For each indicator, an unpenalised logistic model related the binary recorded outcome to the standardised score. Exponentiating its coefficient gives the multiplier of the odds associated with a one-standard-deviation increase. The naturalisation analysis includes every eligible species–country pair once, even when multiple model repetitions evaluated the pair. Country clustering was used for regression uncertainty, with the CR1 finite-sample correction and $t(82)$ intervals. The global invasion analysis used individual species as the observational units and Wald intervals. Supplementary Table 5 gives estimates and population sizes.

Main-text Fig. 2a–h shows separate logistic fits and 15 quantile bins. Ties remain together. In panels b and d the recorded percentages use a logarithmic axis. Boxes span the interquartile range (IQR) and centre lines mark medians. Whiskers extend to observations within 1.5 IQRs of the box and outlying points are omitted. Naturalisation bin intervals use 2,000 country resamples and invasion bins use Wilson intervals. In main-text Fig. 3 the percentage-point differences and Wilson interval limits are relative to the fixed cohort-wide proportion for each outcome.

Main-text Fig. 2i,j uses the full catalogue and register groups defined in Supplementary Note 1. We checked all 99,715 selected assemblages against the original resident lists and species vectors. Each violin includes all entries in its group. Gaussian kernel densities use Scott’s bandwidth and are truncated to the observed range. Violin widths share one density scale per indicator. White points and black bars show medians and IQRs.

The full comparison uses 399 invasive entries and 11,539 other naturalised entries. The GloNAF-restricted comparison retains 363 invasive entries against the same 11,539 other naturalised entries. The latter count includes the three additional synonym-linked names. A missing GISD invasive label gives no evidence of an explicit non-invasive assessment. We calculated the median difference, the probability of superiority $A = \Pr(X_{\mathrm{I}} > X_{\mathrm{N}}) + 0.5 \Pr(X_{\mathrm{I}} = X_{\mathrm{N}})$ and Cliff’s delta $= 2A - 1$ (Supplementary Table 5d). The scores are those of invasive and other naturalised entries, respectively. All cross-group pairs have equal weight. The null reference for $A$ is 0.5 and for delta it is zero.

## Rank thresholds and sensitivity analyses

We ranked $F$ and $R$ separately across all 99,715 name entries in descending order, using average ranks for ties. Ranks $\leq$ 9,971.5 selected the highest-scoring decile (9,971 entries per indicator). The proportion ratio divides the fraction of invasive entries in this set by the fraction of other naturalised entries in it (Supplementary Table 5e). This measures concentration near the top of a ranking. Supplementary Fig. 10 shows the same comparison at 1%, 5%, 10% and 20% without subsampling. Only four of 399 invasive entries fell in the top 1% for $R$, giving a wide interval with a lower limit of zero. $F$ and $R$ were strongly correlated in the combined two-group catalogue (Pearson $r = 0.887$). Separate contrasts cannot establish independent effects.

For each of 5,000 bootstrap resamples, we sampled 2,957 genera with replacement and retained all entries of each sampled genus, defining genus from the first token of each recorded name. We applied identical genus multiplicities across status groups and indicators and filtered the same draws for the GloNAF-restricted comparison. Group totals and pairwise weights varied with each draw while scores, ranks and thresholds stayed fixed, with the 2.5th and 97.5th percentiles providing marginal intervals. Genus blocking partially accounts for dependence among names without merging synonyms or modelling phylogeny. The intervals are conditional on the learned vectors, selected vegetation contexts and recorded labels and exclude model-training uncertainty.

The pooled AUC panels of main-text Fig. 3 compare recorded naturalisations with unlabelled candidates, or invasive with explicitly non-invasive assessments, across the relevant descriptive cohort. Country-block bootstrap intervals use 2,000 resamples. Naturalisation estimates were calculated from exact country-pair rank counts, which reproduce direct pooled ranks while allowing efficient resampling of the large cohort. These pooled AUCs summarise descriptive ordering. Country-held-out screening instead calculates performance within each test country before averaging countries (Supplementary Note 5).

Two alternative summaries test sensitivity to the ecological reference for the same 11,899 naturalised species and 363 invasive designations. The first averages the focal–community cosine and the largest focal–resident cosine separately across eligible vegetation plots (Supplementary Fig. 2). The second uses the normalised mean of eligible plot vectors and the closest resident from the union of resident species across those plots (Supplementary Fig. 3). The candidate and its verified synonyms are removed first. Community and nearest-resident similarities remain positively associated with invasive designation under both summaries. The main $F$ and $R$ definitions refer to a single selected assemblage.

**Supplementary Note 5**

# Country-held-out prediction and indicator comparisons

The explicit invasion dataset contains 1,396 alien species–country assessments across 83 countries, of which 1,306 were invasive and 90 non-invasive. Entire countries were assigned to five outer folds, with three repetitions using seeds 0, 101 and 202. Countries lacking both assessment classes contributed to known-positive retrieval but not within-country AUC. Fifty-four countries contributed to AUC, and all 83 contributed to recall. Test countries were excluded from fitting and internal selection.

The invasion recommender used fixed species vectors and attention-weighted recipient summaries, with features $[s, r, s - r, s \times r]$. The objective combined within-country BPR with country- and class-balanced binary cross-entropy at weight 0.25. Neural selection considered hidden widths 64 and 128, 40 and 100 epochs, and weight decay 0.001 and 0.01 in inner country folds, using equal-country AUC. The models had two hidden layers and dropout 0.15. Predictions were generated from the fitted outer-fold models using focal-excluded evaluation communities.

The naturalisation comparator in the invasion analysis used the country-held-out GloNAF models from the same outer partitions, with the evaluation target switched to invasive designation. The same naturalisation scores were evaluated against naturalisation records for Supplementary Table 7 and the naturalisation panel of Supplementary Fig. 5. These models used three hidden layers of width 512, dropout 0.15, batches of 512 and 60 epochs, with positive naturalisation labels from test countries excluded from fitting. The full-data application models used in main-text Fig. 4 and Supplementary Figs. 7–9 were fitted separately from these cross-validation models.

The seven indicator comparators were $F$, $-R$, $F - R$, nonlinear $F$, nonlinear $R$, linear $F + R$ and nonlinear $F + R$. The fixed scores were used in their stated directions. Linear $F + R$ used a signed direction search, optimised for mean within-country AUC in inner country folds. Nonlinear controls were selected among quadratic-feature logistic models, cubic-spline logistic models and histogram gradient boosting. Logistic inverse penalties were 0.03, 0.3, 3 and 30. Spline models used three or five knots. Boosting used learning rate 0.05, 100 or 200 iterations, seven or 15 leaves, minimum leaf size 15 and $L_2$ penalty 1 or 10. Selected parameters were fitted on each outer training partition, using the same $F$ and $R$ definitions as the final evaluation.

Candidate pools began with the named species vocabulary and applied common native-status, conflict and recipient-support rules. All nine methods ranked the same candidates. Explicitly assessed positives remained in the candidate pool. Unassessed species were eligible screening candidates. Explicit invasive and non-invasive assessments defined the AUC comparison. The naturalisation outcome used GloNAF-recorded positives. Three repeat-specific metrics were first averaged within each country, followed by equal-country averaging. Paired differences used the same bootstrap country samples for both methods. Supplementary Tables 6–8 report point estimates, 95% intervals and the number of contributing countries.

Supplementary Fig. 4 compares recall at ten and 100 candidates for the nine invasion approaches. Supplementary Fig. 5 shows the full-pool retrieval curves for invasion and naturalisation. Supplementary Fig. 6 shows paired differences between the invasion recommender and the retained comparators. AUC and recall describe different aspects of screening. AUC uses the explicitly assessed outcome contrast, whereas recall asks how many eligible known positives occur near the top of the full candidate list. The relative ordering of methods at one cutoff need not extend to longer lists, as shown by the naturalisation and invasion models at 100 candidates.

### Supplementary Note 6

## Global application, candidate annotations and source comparisons

The global application uses the fitted naturalisation and invasion recommendation models. The naturalisation model has three hidden layers of width 512 and was trained for 60 epochs, whereas the invasion model has two hidden layers of width 128 (dropout 0.15, weight decay 0.001) and was trained for 100 epochs on all 1,396 explicit assessments. Recipient summaries comprise up to 64 centroids representing observed vegetation plots and GBIF cells, whereas the separate screening evaluations in Supplementary Notes 3 and 5 reconstruct recipient inputs after focal removal.

Each model scored all named entries before recipient eligibility filtering. Native and conflicting establishment records were excluded, while known naturalisation and invasive records remained eligible and were displayed as annotations. This convention is followed throughout main-text Fig. 4 and Supplementary Figs. 7–9. Country-level GISD invasive designations remain country-level annotations in subnational lists, and unknown origin status is carried through to the output for local checking. Ties are resolved alphabetically by taxon name when producing lists of ten.

Supplementary Fig. 7 compares the two target rankings across 957 regions, showing the distribution of shared entries in the top ten and of Spearman correlations across the full eligible rankings. Supplementary Fig. 8 compares vegetation-only with vegetation-plus-GBIF summaries across the 478 regions with both sources, showing region counts for each overlap and empirical cumulative distributions of rank correlations. Species vectors, model weights, candidate names and status rules were held fixed in the source comparison, and both agreement measures were computed over the common eligible candidate set under the same fitted models and eligibility rules.

Supplementary Fig. 9 summarises the worldwide register membership of species occupying the regional top-ten positions. Entries are classified as GISD-listed invasive, other GloNAF-naturalised, or absent from both registers, with invasive designation taking precedence. Each target has 9,570 positions across 957 regions. A species can occupy positions in multiple regions. These labels describe register membership anywhere and are distinct from recipient-specific naturalisation and country-specific invasion annotations. Supplementary Table 9 gives the counts and proportions.

The worked example uses *Lantana camara* and Victoria, Australia. Main-text Fig. 4a maps rank percentiles separately for naturalisation and invasion. The Victoria lists contain the first ten eligible candidates from each model, retaining known records, and the model-score axes preserve each model’s own scoring scale. The recovery curves describe retrieval of the source records by these fitted application models. For panel e, the selected assemblage maximises focal-excluded community fit; its 16 remaining residents yield $F = 0.746$ and $R = 0.817$. The ten displayed residents are ordered by individual similarity and carry local naturalisation and country invasive-status annotations, with the highest-scoring resident defining $R$. Whereas the application rankings use observed vegetation summaries, this local comparison excludes the focal species.

# Supplementary Figures

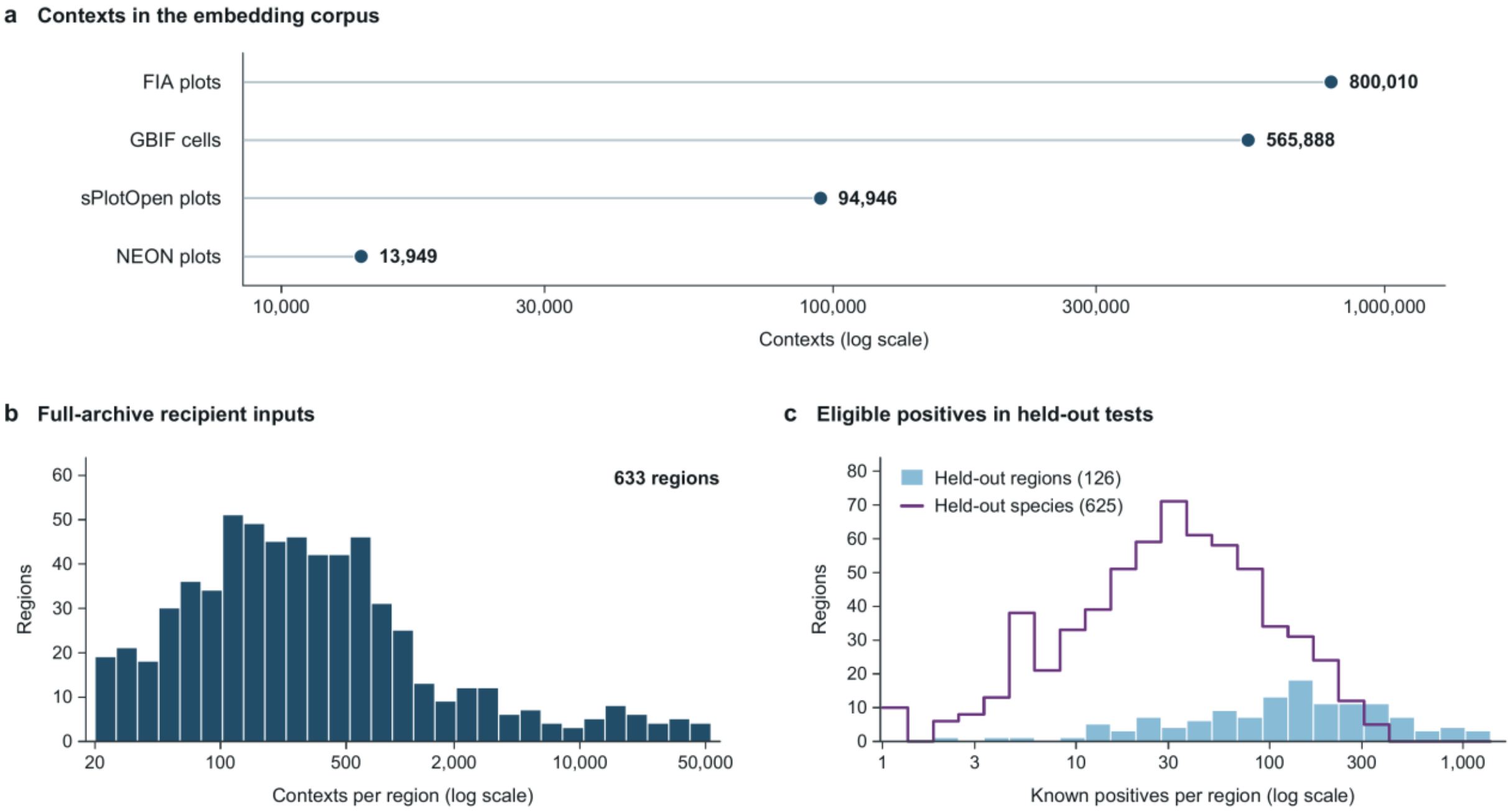

**Supplementary Fig. 1 | Embedding corpus and regional naturalisation tests. a,** Numbers of vegetation plots or occurrence cells in the corpus before exclusions, shown on a logarithmic scale. FIA is the Forest Inventory and Analysis programme, GBIF the Global Biodiversity Information Facility and NEON the National Ecological Observatory Network. **b,** Number of vegetation plots and GBIF cells per region across the 633 regions in tier 1 before focal exclusion. **c,** Eligible positive counts per region after focal exclusion for held-out regions (126 regions, bars) and held-out species (625 regions, step outline). The horizontal axes in **b,c** use logarithmic scales and bins of equal logarithmic width within a panel. Supplementary Table 1 gives candidate support.

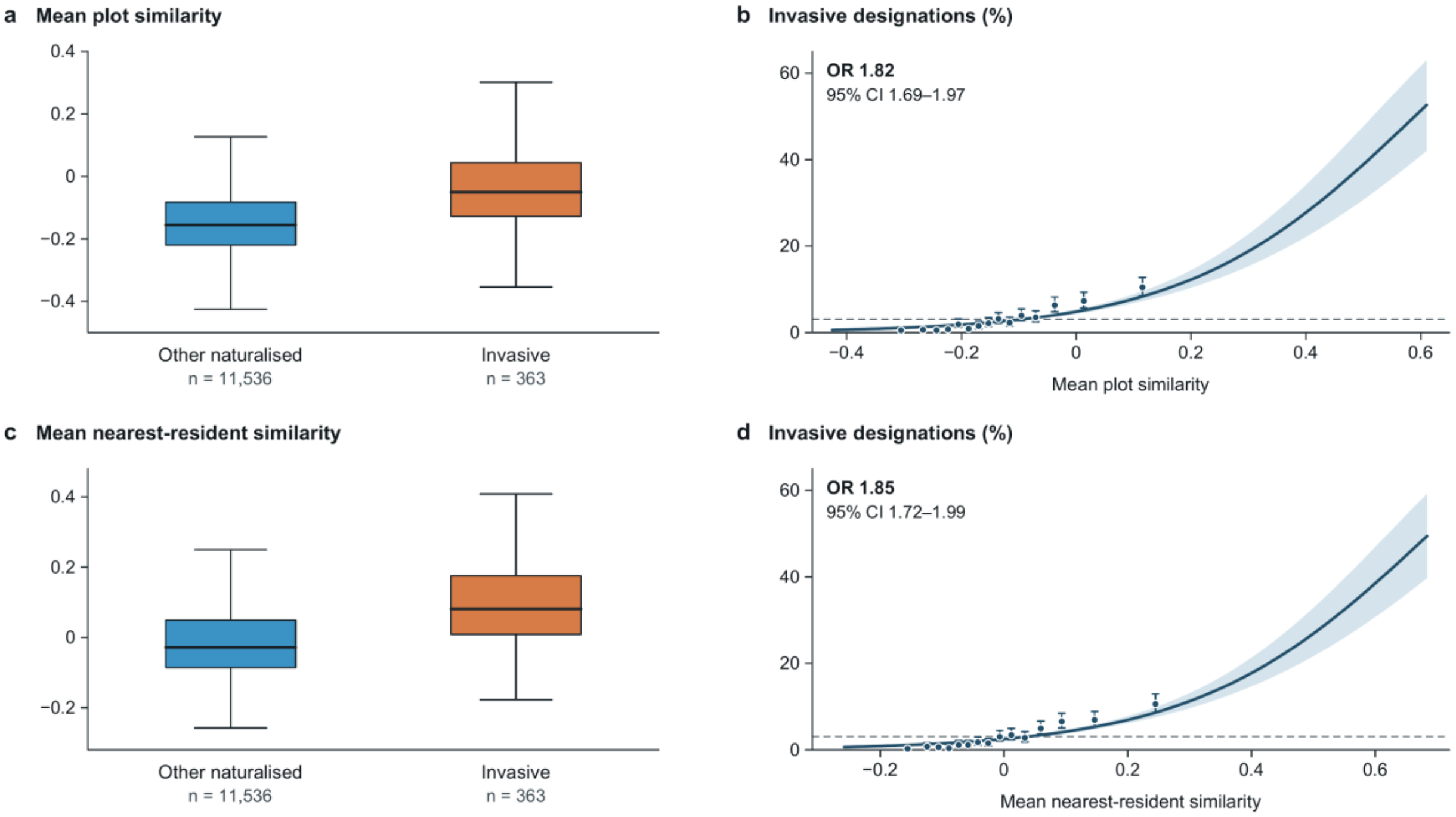

**Supplementary Fig. 2 | Invasive designation and similarities averaged across plots. a,b,** Distribution and association of the mean similarity to eligible vegetation plots. **c,d,** Distribution and association of mean nearest-resident similarity. After removing the candidate and its verified synonyms from each plot, we averaged the plot cosine and the highest resident cosine separately across eligible plots. The cohort includes 11,899 naturalised species, 363 designated invasive. Boxes show medians and interquartile ranges (IQRs). Whiskers extend to observations within 1.5 IQRs of the box and outlying points are omitted. Points show proportions in 15 quantile bins with Wilson 95% confidence intervals (CIs). Curves and shading show unpenalised logistic fits and Wald 95% CIs. Dashed lines mark the overall proportion. Odds ratios (ORs) are per standard deviation.

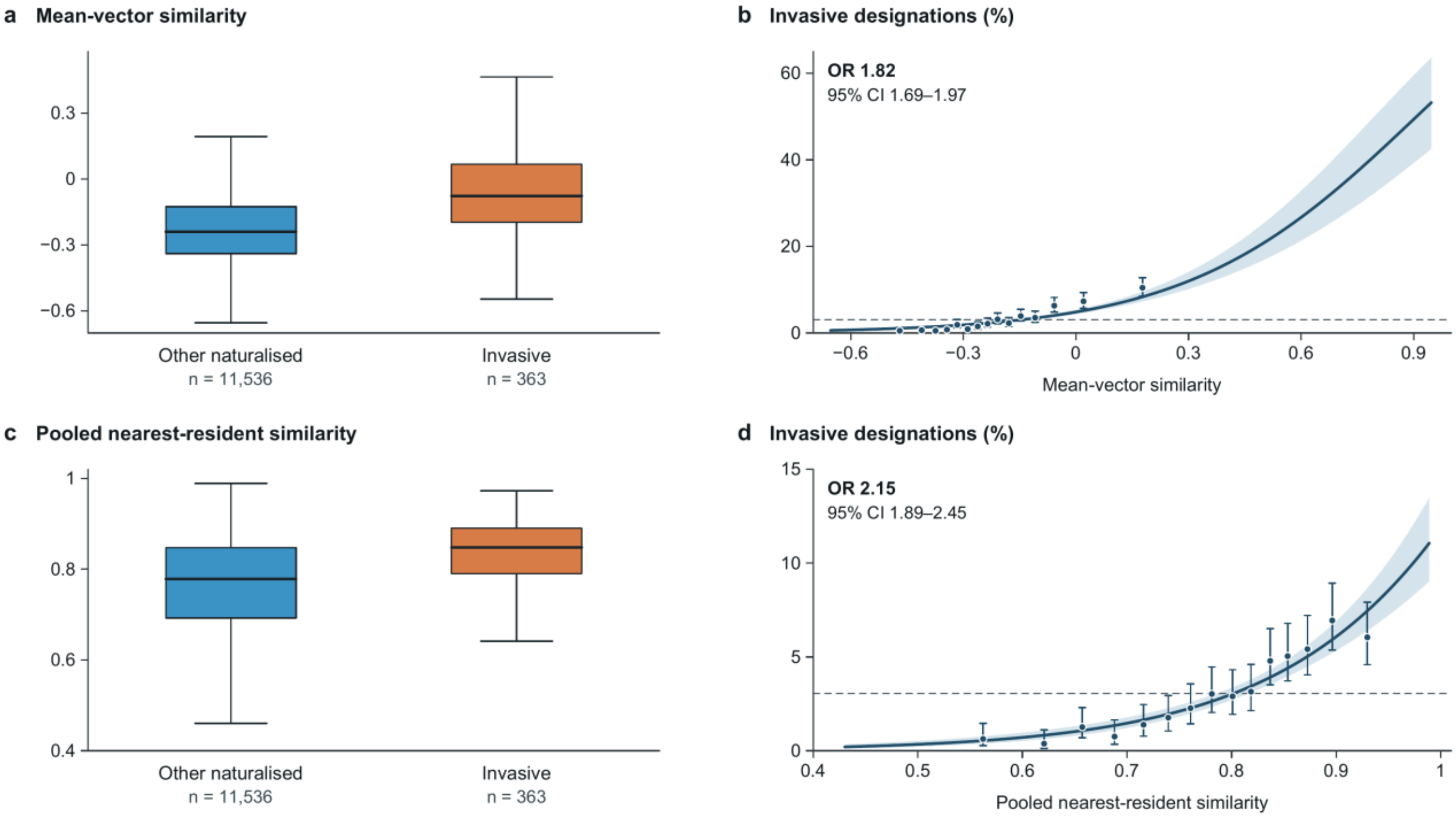

**Supplementary Fig. 3 | Invasive designation and a pooled vegetation reference. a,b,** Similarity of the focal species to the normalised mean of eligible plot vectors. **c,d,** Similarity to the closest resident in the union of species across eligible plots. Both comparisons remove the candidate and its verified synonyms first. The cohort includes 11,899 naturalised species, 363 designated invasive. Boxes show medians and interquartile ranges (IQRs). Whiskers extend to observations within 1.5 IQRs of the box and outlying points are omitted. Points show proportions in 15 quantile bins with Wilson 95% confidence intervals (CIs). Curves and shading show unpenalised logistic fits and Wald 95% CIs. Dashed lines mark the overall proportion. Odds ratios (ORs) are per standard deviation.

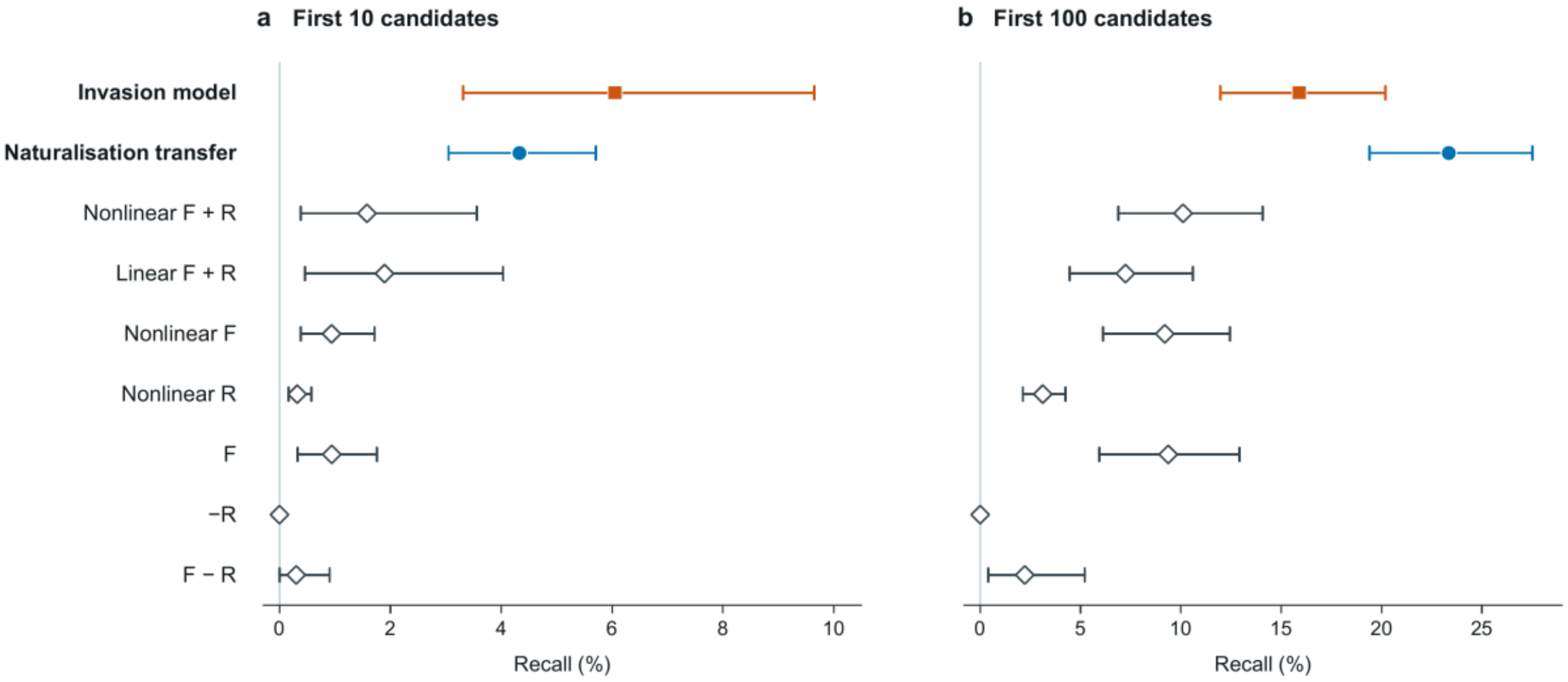

**Supplementary Fig. 4 | Recovery of known invaders from the full candidate pool. a,b,** Mean recall among the first ten (**a**) and 100 (**b**) candidates in 83 held-out countries. Points give equally weighted country means. Bars show 95% intervals from 2,000 country-bootstrap samples after averaging three repetitions within each country. The same candidate sets and records are used throughout. $F$ and $R$ refer to the same best-matching assemblage after focal exclusion. The naturalisation model uses no positive labels from test countries and is evaluated here against invasive designations. Numerical estimates are in Supplementary Table 6.

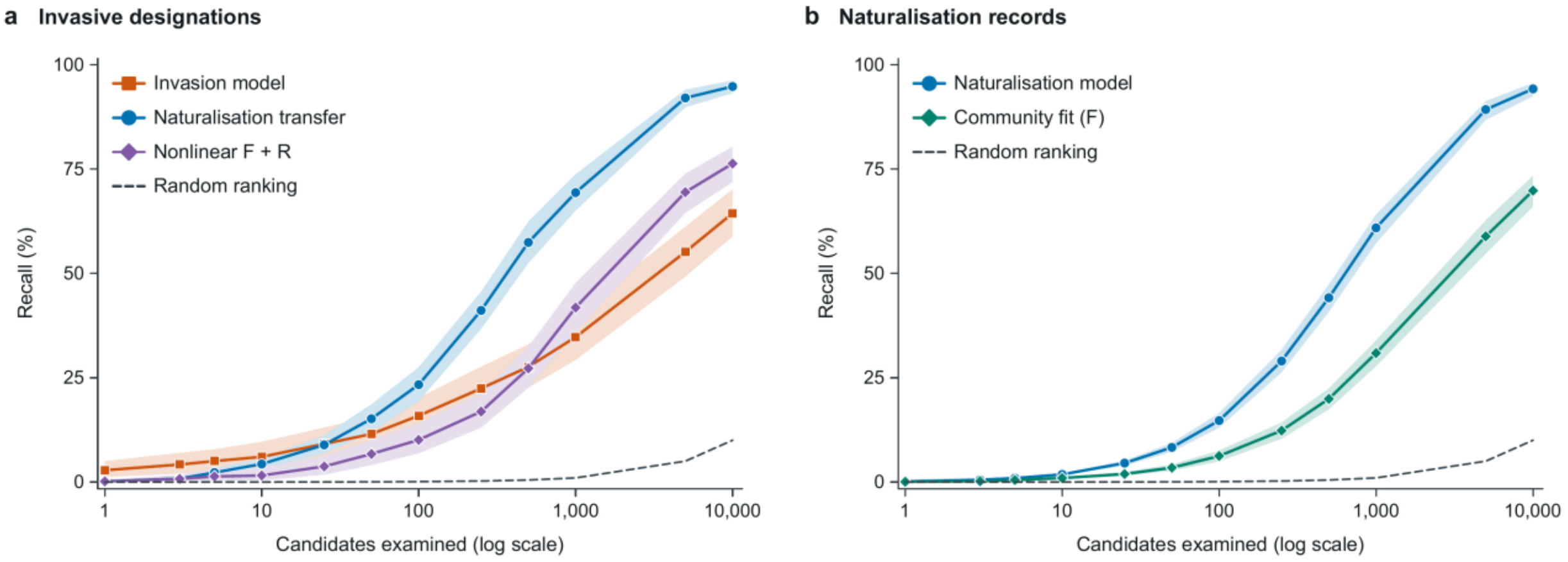

**Supplementary Fig. 5 | Country-held-out retrieval as the candidate list grows. a,** Recovery of known invaders by the invasion model, the naturalisation model applied to invasion and nonlinear $F + R$. **b,** Recovery of recorded naturalisations by the naturalisation model and $F$. Points show mean recall across 83 countries, with expected recovery for tied scores. We averaged three repetitions within countries and weighted countries equally. Shading gives 95% intervals from 2,000 country-bootstrap samples. Dashed lines show expected recovery under random ordering. Models share the eligible candidate pools within each comparison. The horizontal axis is logarithmic. Main-text Fig. 4c uses separate fitted application models.

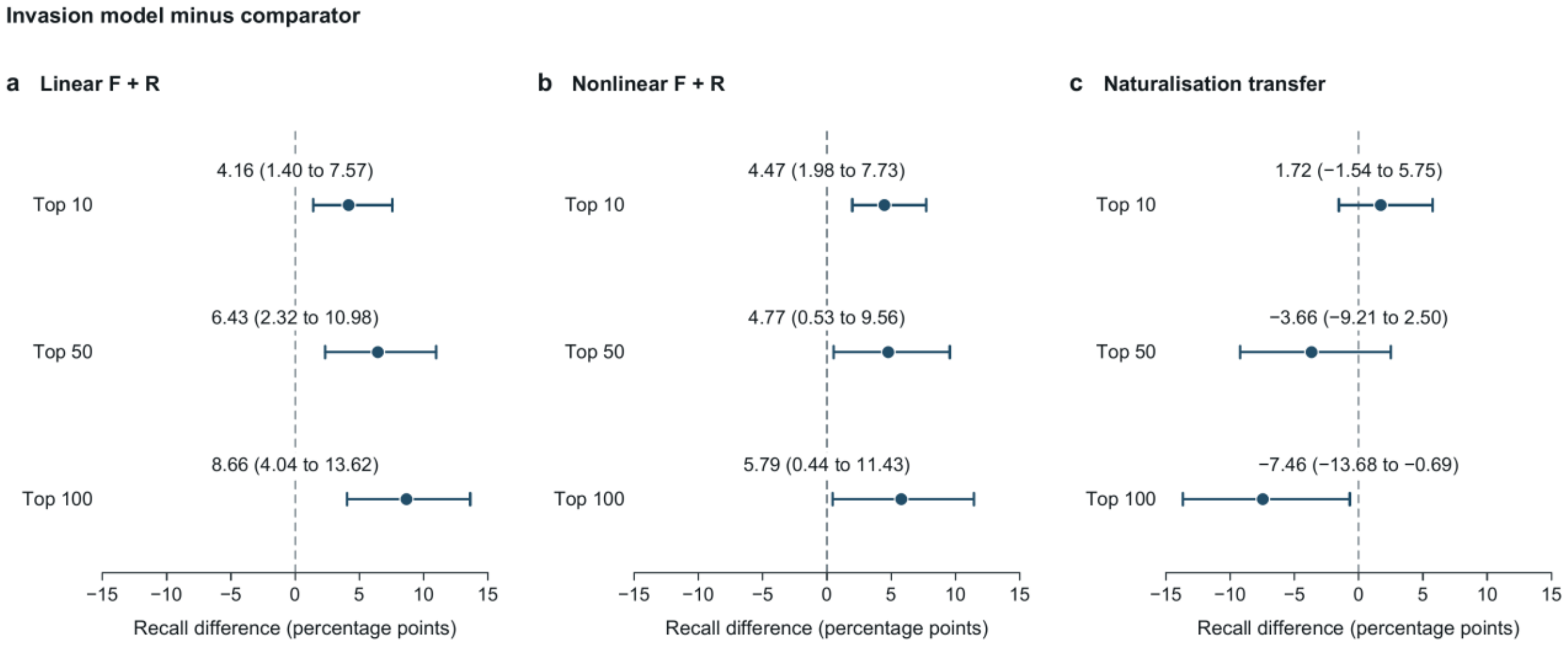

**Supplementary Fig. 6 | Paired differences in recovery of known invaders. a–c,** Mean recall for the invasion model minus recall for linear $F + R$ (**a**), nonlinear $F + R$ (**b**) or the naturalisation model transferred to the invasion target (**c**). Points and printed values are percentage-point differences at ten, 50 and 100 candidates. Bars and parenthetical ranges give 95% intervals from 2,000 paired bootstrap resamples of the same 83 countries after averaging three repetitions within each country. Zero indicates equal recovery. Supplementary Table 8 gives all paired comparisons.

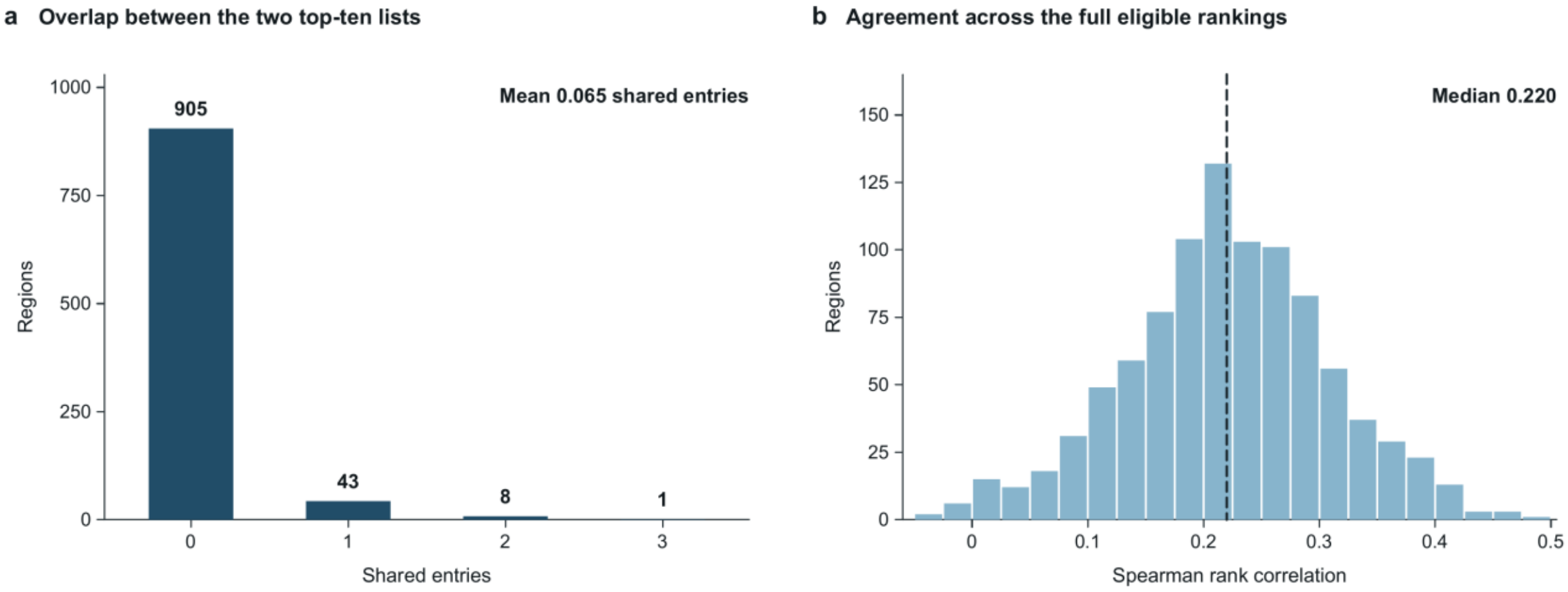

**Supplementary Fig. 7 | Agreement between the two application rankings. a,** Number of regions by the count of shared entries in the two top-ten lists. Across 957 regions the lists shared 0–3 entries. Numbers above the bars are region counts. **b,** Distribution of Spearman correlations between complete eligible rankings in the same regions. The dashed line marks the median. Both models use the same observed vegetation plots and GBIF cells and retain known naturalisation and invasion records. These descriptive comparisons concern the fitted application models.

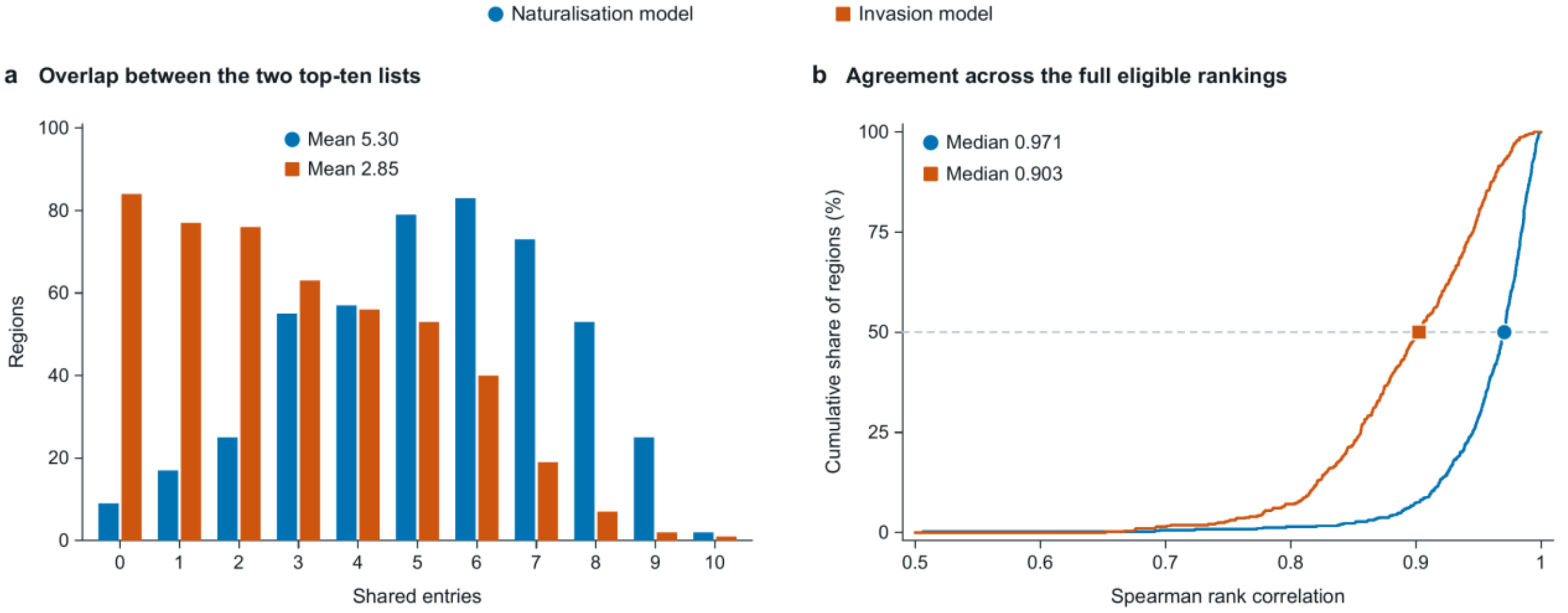

**Supplementary Fig. 8 | Sensitivity of application rankings to recipient vegetation sources.** For each model we compared vegetation plots alone with vegetation plots plus GBIF cells in the same 478 regions. We held species vectors, model weights, candidate eligibility and known outcome records fixed. **a,** Region counts by the number of shared entries between the two top-ten lists. Labels give model-specific means. **b,** Empirical cumulative distributions of Spearman correlations between full rankings under the two source choices. The horizontal line marks 50% and the symbols give the medians. Supplementary Table 9a also reports mean Jaccard similarity.

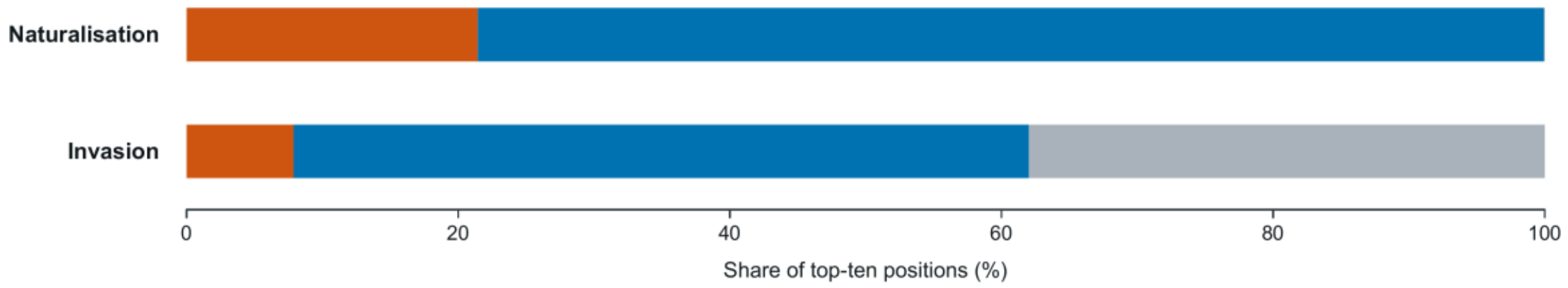

| | Invasive | Other naturalised | Neither register |
|---|---|---|---|
| Naturalisation | 2,052 (21.44%) | 7,513 (78.51%) | **5 (0.05%)** |
| Invasion | 755 (7.89%) | 5,179 (54.12%) | 3,636 (37.99%) |

**Supplementary Fig. 9 | Worldwide register membership of regional top-ten candidates.** Bars show the share of the 9,570 positions per target across 957 regions. Counts and percentages are printed below. Orange marks species with an invasive designation in GISD anywhere, blue marks other species recorded as naturalised in GloNAF and grey marks those absent from both registers. Only five naturalisation positions fall in the last category. A species may occur in multiple regions. Lists retain known outcomes after native and conflicting status exclusions. These worldwide groups differ from the regional and country annotations in main-text Fig. 4.

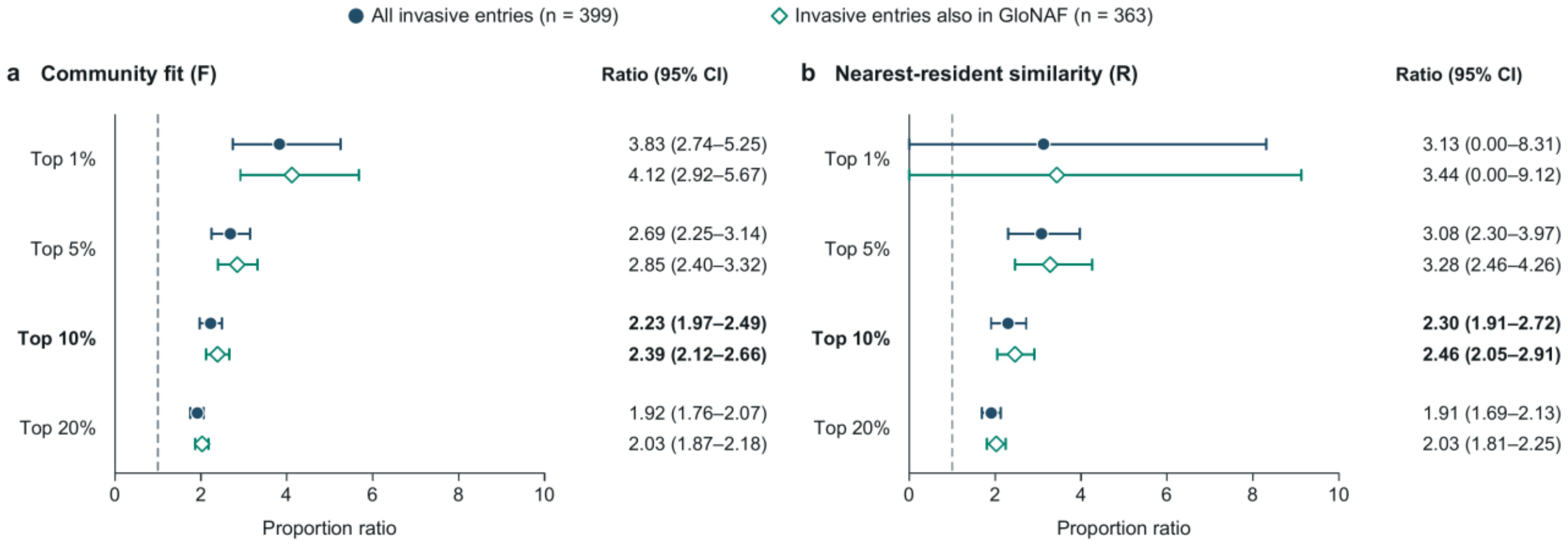

**Supplementary Fig. 10 | Concentration of invasive entries at four catalogue rank thresholds. a,b,** Community fit ($F$) and nearest-resident similarity ($R$) in the full catalogue. For each indicator the ratio compares the proportion of invasive entries above a given threshold with the proportion of other naturalised entries above the same threshold. Filled circles use all 399 invasive entries. Open diamonds restrict the invasive group to the 363 also recorded in GloNAF. Both use the same 11,539 other naturalised entries. Average ranks for ties and cutoffs refer to the complete set of 99,715 name entries. Bars and parenthetical ranges give marginal 95% intervals from 5,000 joint genus-block bootstrap draws. The dashed line indicates a ratio of one. Bold entries mark the decile comparison in Supplementary Table 5e. Only four invasive entries were in the top 1% for $R$. Supplementary Data 2 gives the counts, cutoffs and resampling settings.

# Supplementary Tables

## Supplementary Table 1a | Analysis populations and sources

| Analysis | Population | Recipient source | Outcome and candidate scope |
| --- | --- | --- | --- |
| Regional naturalisation | 633 full and 187 reserved regions before split restrictions | Vegetation plots and GBIF cells | GloNAF recorded versus unlabelled, input-supported named catalogue |
| Matched environmental comparison | 170 full and 60 reserved regions before split restrictions | sPlotOpen plots with complete environmental records | Three arms share candidates, records and evaluation plots |
| Naturalisation associations | 8,273,654 pairs, 46,737 positives, 83 countries | Vegetation plots and GBIF cells | Recorded versus unlabelled, country candidate eligibility |
| Global invasion associations | 11,899 naturalised species, 363 invasive | Global vegetation plots | Invasive designation anywhere versus other naturalised species |
| Full-catalogue distributions | 99,715 named entries, 11,902 GloNAF-labelled, 399 GISD-invasive | Global vegetation plots | Exclusive status groups in main-text Fig. 2i,j and Supplementary Fig. 10 |
| Country invasion associations | 1,396 assessments, 1,306 invasive, 90 non-invasive, 83 countries | Vegetation plots within country | Explicit assessment outcomes |
| Country-held-out screening | 83 countries for recall, 54 for invasion AUC | Vegetation plots and GBIF cells at evaluation | Nine invasion approaches and two naturalisation approaches on matched candidates |
| Global application | 957 regions, 184 countries and territories | Vegetation-plus-GBIF centroids | Known outcomes retained. Native and conflicting records excluded |

The regional benchmark, the country tests and the application use different eligibility rules. The two country cohorts cover 83 countries. Country-specific invasion associations use vegetation plots, whereas country-held-out screening also uses GBIF cells.

## Supplementary Table 1b | Realised support in regional evaluations

| Dataset | Tier | Split | Regions | Countries | Candidates per region | Positives per region |
| --- | --- | --- | --- | --- | --- | --- |
| Environment | 1 | Held-out region | 35 | 22 | 22,941 | 4–876 |
| Environment | 1 | Held-out species | 170 | 70 | 19,521–19,523 | 1–217 |
| Environment | 1 | Random | 170 | 70 | 22,109–22,938 | 1–209 |
| Environment | 2 | Held-out region | 10 | 6 | 14,956 | 17–325 |
| Environment | 2 | Held-out species | 60 | 15 | 13,253 | 1–148 |
| Environment | 2 | Random | 60 | 15 | 14,346–14,953 | 1–152 |
| Environment | 3 | Held-out region | 10 | 6 | 14,956 | 17–325 |
| Environment | 3 | Held-out species | 60 | 15 | 13,253 | 1–148 |
| Environment | 3 | Random | 60 | 15 | 14,346–14,953 | 1–152 |
| Full archive | 1 | Held-out region | 126 | 46 | 99,705–99,715 | 2–1,388 |
| Full archive | 1 | Held-out species | 625 | 150 | 91,069–91,083 | 1–382 |
| Full archive | 1 | Random | 633 | 155 | 98,242–99,715 | 1–369 |
| Full archive | 2 | Held-out region | 37 | 13 | 99,705–99,715 | 4–1,116 |
| Full archive | 2 | Held-out species | 186 | 25 | 95,210–95,219 | 1–295 |
| Full archive | 2 | Random | 187 | 25 | 98,575–99,713 | 1–285 |
| Full archive | 3 | Held-out region | 37 | 13 | 99,705–99,715 | 4–1,116 |
| Full archive | 3 | Held-out species | 186 | 25 | 95,210–95,219 | 1–295 |
| Full archive | 3 | Random | 187 | 25 | 98,575–99,713 | 1–285 |

Ranges give the minimum and maximum across included regions. A single number denotes an identical count throughout. Tier 1 covers the full geography. Tiers 2 and 3 cover the reserved geography with full and geographically restricted embeddings, respectively.

## Supplementary Table 2 | Model and evaluation settings

| Component | Settings |
| --- | --- |
| Species vectors | 128 dimensions, normalised sum of family, genus and species residual components |
| Embedding encoder | 2 induced set-attention blocks, 16 inducing points, 4 heads, 64-dimensional variational summary |
| Embedding objective | 15% masking, 4,096 sampled negatives, cosine-logit multiplier 14, at least 3 training members |
| Embedding optimisation | AdamW, learning rate 0.001, batch 64, 10 epochs, residual penalty 0.01, genus penalty 0.001, KL weight 0.001 |
| Evaluation assemblages | Remove focal taxon and verified synonyms, at least 2 other residents, at least 20 valid contexts per recipient |
| Recipient centroid summary | MiniBatchKMeans on raw resident-vector means, at most 64 centroids, normalise centroids after clustering |
| Regional naturalisation ranker | Width 512, depth 2 or 3, dropout 0.15, BPR, AdamW, weight decay 0.00001, maximum learning rate 0.001, at most 60 epochs |
| Country naturalisation ranker | Width 512, depth 3, dropout 0.15, BPR, 60 epochs, batch 512, all test-country labels withheld |
| Invasion ranker selection | Width 64 or 128, depth 2, dropout 0.15, 40 or 100 epochs, weight decay 0.001 or 0.01, inner country AUC |
| Invasion objective | Equal-country BPR plus 0.25 times equal-country class-balanced binary cross-entropy |
| Country partitions | 5 outer folds, 3 repeats, seeds 0, 101 and 202, whole-country separation |
| Abiotic input | 18 climate/water-balance variables plus 18 soil measurements/depth contrasts, 146 derived pair features |
| Intervals | 2,000 country resamples for evaluation, CR1 with 82 degrees of freedom for naturalisation logistic fits, Wilson intervals for the specified bins |

BPR denotes Bayesian personalised ranking. The invasion model uses two hidden layers. Supplementary Notes 2, 3 and 5 give the selection and validation procedures. The catalogue contrasts in Supplementary Note 4 use a separate genus-block bootstrap.

## Supplementary Table 3 | Matched environmental comparisons

| Tier | Split | Predictors | Regions | Countries | PU-AUC (95% CI) | Recall at 10 (%) (95% CI) | Recall at 100 (%) (95% CI) |
| --- | --- | --- | --- | --- | --- | --- | --- |
| 1 | Random | Composition | 170 | 70 | 0.974 (0.970–0.977) | 6.12 (4.79–7.74) | 33.36 (30.22–36.52) |
| 1 | Random | Abiotic | 170 | 70 | 0.830 (0.812–0.847) | 1.12 (0.68–1.63) | 8.26 (6.35–10.22) |
| 1 | Random | Combined | 170 | 70 | 0.936 (0.928–0.944) | 4.52 (3.43–5.77) | 29.12 (26.25–31.82) |
| 1 | Held-out region | Composition | 35 | 22 | 0.976 (0.971–0.980) | 2.72 (2.04–3.48) | 25.10 (21.02–29.69) |
| 1 | Held-out region | Abiotic | 35 | 22 | 0.861 (0.844–0.878) | 0.97 (0.65–1.35) | 8.63 (6.95–10.42) |
| 1 | Held-out region | Combined | 35 | 22 | 0.924 (0.912–0.936) | 2.41 (1.92–2.99) | 17.46 (15.10–19.98) |
| 1 | Held-out species | Composition | 170 | 70 | 0.980 (0.976–0.984) | 12.80 (10.75–15.16) | 58.68 (54.35–63.04) |
| 1 | Held-out species | Abiotic | 170 | 70 | 0.880 (0.867–0.892) | 2.28 (1.49–3.11) | 16.62 (14.21–19.24) |
| 1 | Held-out species | Combined | 170 | 70 | 0.938 (0.928–0.947) | 15.10 (12.76–17.60) | 50.50 (46.35–54.49) |
| 2 | Random | Composition | 60 | 15 | 0.966 (0.958–0.973) | 5.86 (3.36–8.79) | 38.43 (31.92–44.83) |
| 2 | Random | Abiotic | 60 | 15 | 0.873 (0.843–0.902) | 2.12 (1.03–3.48) | 17.87 (13.73–22.90) |
| 2 | Random | Combined | 60 | 15 | 0.925 (0.905–0.943) | 6.38 (4.61–8.25) | 33.08 (29.57–37.16) |
| 2 | Held-out region | Composition | 10 | 6 | 0.972 (0.962–0.982) | 3.59 (1.91–5.01) | 29.96 (25.08–35.35) |
| 2 | Held-out region | Abiotic | 10 | 6 | 0.872 (0.843–0.900) | 1.82 (0.86–2.72) | 11.81 (8.56–14.94) |
| 2 | Held-out region | Combined | 10 | 6 | 0.946 (0.936–0.956) | 2.85 (1.64–3.91) | 28.18 (25.69–30.16) |
| 2 | Held-out species | Composition | 60 | 15 | 0.981 (0.976–0.986) | 16.24 (12.29–21.42) | 65.30 (58.92–71.82) |
| 2 | Held-out species | Abiotic | 60 | 15 | 0.864 (0.839–0.889) | 7.54 (4.36–10.75) | 24.09 (19.49–29.64) |
| 2 | Held-out species | Combined | 60 | 15 | 0.936 (0.922–0.951) | 14.68 (10.99–18.41) | 47.39 (40.41–53.30) |
| 3 | Random | Composition | 60 | 15 | 0.962 (0.952–0.970) | 5.98 (3.95–8.17) | 38.45 (32.52–45.17) |
| 3 | Random | Abiotic | 60 | 15 | 0.869 (0.840–0.898) | 1.82 (1.07–2.58) | 18.26 (13.48–24.50) |
| 3 | Random | Combined | 60 | 15 | 0.916 (0.896–0.936) | 4.94 (3.17–6.69) | 28.22 (24.65–32.54) |
| 3 | Held-out region | Composition | 10 | 6 | 0.973 (0.966–0.982) | 4.04 (2.54–5.48) | 29.38 (25.56–33.84) |
| 3 | Held-out region | Abiotic | 10 | 6 | 0.874 (0.846–0.901) | 2.06 (1.02–3.04) | 11.82 (8.93–14.79) |
| 3 | Held-out region | Combined | 10 | 6 | 0.943 (0.933–0.953) | 4.11 (3.19–5.00) | 25.79 (23.02–29.29) |
| 3 | Held-out species | Composition | 60 | 15 | 0.980 (0.970–0.987) | 17.64 (14.21–20.95) | 68.04 (61.97–74.20) |
| 3 | Held-out species | Abiotic | 60 | 15 | 0.860 (0.836–0.886) | 5.80 (4.18–7.45) | 22.65 (18.87–27.82) |
| 3 | Held-out species | Combined | 60 | 15 | 0.917 (0.897–0.938) | 14.34 (11.15–17.39) | 41.12 (36.91–45.13) |

All three models share evaluation plots, candidates, labels and partitions. Regions are averaged within countries and countries weighted equally. Intervals use 2,000 country-block resamples. Recall is the percentage of eligible recorded positives recovered at the stated list length. Tier definitions are in Supplementary Table 1b.

### Supplementary Table 4 | Naturalisation evaluation across the broader regional archive

| Tier | Split | Regions | Countries | PU-AUC (95% CI) | Recall at 100 (%) (95% CI) |
|---|---|---|---|---|---|
| 1 | Held-out region | 126 | 46 | 0.989 (0.987–0.991) | 25.00 (22.08–28.44) |
| 1 | Held-out species | 625 | 150 | 0.984 (0.981–0.986) | 49.99 (47.17–53.03) |
| 1 | Random | 633 | 155 | 0.982 (0.980–0.985) | 23.12 (21.07–25.22) |
| 2 | Held-out region | 37 | 13 | 0.985 (0.980–0.989) | 19.12 (14.98–24.11) |
| 2 | Held-out species | 186 | 25 | 0.980 (0.974–0.985) | 43.11 (39.33–47.02) |
| 2 | Random | 187 | 25 | 0.982 (0.977–0.986) | 20.50 (16.00–24.86) |
| 3 | Held-out region | 37 | 13 | 0.985 (0.981–0.989) | 18.85 (14.57–24.03) |
| 3 | Held-out species | 186 | 25 | 0.974 (0.963–0.982) | 41.41 (36.13–46.60) |
| 3 | Random | 187 | 25 | 0.980 (0.974–0.985) | 22.19 (17.99–26.47) |

Country-weighted estimates for the composition model with 95% intervals from 2,000 country-block resamples. The broader archive combines vegetation plots and GBIF cells and includes regions lacking complete environmental inputs. Tier definitions are in Supplementary Table 1b.

### Supplementary Table 5a | Descriptive logistic associations

| Outcome | Indicator | Observations | Positives | Odds ratio per SD (95% CI) |
|---|---|---|---|---|
| Naturalisation | $F$ | 8,273,654 pairs | 46,737 | 4.644 (3.998–5.395) |
| Naturalisation | $R$ | 8,273,654 pairs | 46,737 | 3.431 (3.070–3.835) |
| Invasion | $F$ | 11,899 species | 363 | 2.609 (2.297–2.964) |
| Invasion | $R$ | 11,899 species | 363 | 2.276 (2.003–2.587) |

Each indicator is standardised and fitted separately. SD denotes standard deviation. Naturalisation uses country-clustered CR1 intervals with 82 degrees of freedom. Invasive designation uses species-level Wald intervals.

### Supplementary Table 5b | Pooled associations within the observed cohorts

| Outcome | Indicator | Pairs | Pooled AUC (95% CI) |
|---|---|---|---|
| Naturalisation | $F$ | 8,273,654 | 0.852 (0.822–0.876) |
| Naturalisation | $R$ | 8,273,654 | 0.841 (0.812–0.866) |
| Invasion | $F$ | 1,396 | 0.633 (0.517–0.718) |
| Invasion | $R$ | 1,396 | 0.603 (0.515–0.669) |

Both cohorts cover 83 countries. Naturalisation uses PU-AUC. Intervals are based on 2,000 country-block resamples. Supplementary Tables 6 and 7 report mean within-country performance in held-out countries.

## Supplementary Table 5c | Alternative global summaries

| Summary | Odds ratio per SD (95% CI) |
| --- | --- |
| Mean plot similarity | 1.825 (1.694–1.966) |
| Mean nearest-resident similarity | 1.849 (1.718–1.990) |
| Mean-vector similarity | 1.824 (1.693–1.965) |
| Pooled nearest-resident similarity | 2.149 (1.885–2.449) |

Each estimate uses 11,899 naturalised species, including 363 with invasive records. Separate unpenalised logistic fits use Wald intervals. See Supplementary Note 4 and Supplementary Figs. 2 and 3.

## Supplementary Table 5d | Global F and R distribution contrasts

| Comparison | Metric | Medians<br>invasive / other | Median<br>difference | A<br>(95% CI) | Cliff’s delta<br>(95% CI) |
| --- | --- | --- | --- | --- | --- |
| Full catalogue | $F$ | 0.818 / 0.707 | +0.111 | 0.718<br>(0.691–0.744) | 0.435<br>(0.381–0.488) |
| Full catalogue | $R$ | 0.788 / 0.699 | +0.089 | 0.685<br>(0.657–0.713) | 0.371<br>(0.315–0.425) |
| GloNAF restricted | $F$ | 0.829 / 0.707 | +0.122 | 0.742<br>(0.716–0.767) | 0.483<br>(0.432–0.534) |
| GloNAF restricted | $R$ | 0.797 / 0.699 | +0.098 | 0.706<br>(0.679–0.733) | 0.412<br>(0.358–0.465) |

The full comparison uses 399 invasive and 11,539 other naturalised entries. Restriction to GloNAF retains 363 invasive entries and the same comparison group. Median differences are in raw score units. A is the probability that the invasive score is higher, giving half credit for ties. Cliff’s delta equals $2A - 1$. Intervals use 5,000 joint genus-block resamples. Each name retains its own vector.

## Supplementary Table 5e | Enrichment in the highest-scoring decile

| Comparison | Metric | Invasive in<br>top decile | Other naturalised<br>in top decile | Proportion ratio<br>(95% CI) |
| --- | --- | --- | --- | --- |
| Full catalogue | $F$ | 201/399<br>(50.4%) | 2,610/11,539<br>(22.6%) | 2.23<br>(1.97–2.49) |
| Full catalogue | $R$ | 116/399<br>(29.1%) | 1,459/11,539<br>(12.6%) | 2.30<br>(1.91–2.72) |
| GloNAF restricted | $F$ | 196/363<br>(54.0%) | 2,610/11,539<br>(22.6%) | 2.39<br>(2.12–2.66) |
| GloNAF restricted | $R$ | 113/363<br>(31.1%) | 1,459/11,539<br>(12.6%) | 2.46<br>(2.05–2.91) |

A descending average rank $\leq$ 9,971.5 selects 9,971 entries per indicator from the 99,715-entry catalogue. Both comparisons use this same threshold. Ratios divide the invasive proportion by the other naturalised proportion. Intervals use the genus-block bootstrap in Supplementary Table 5d. Supplementary Fig. 10 and Supplementary Data 2 give all four thresholds.

## Supplementary Table 6 | Country-held-out invasion screening

| Method | AUC (95% CI) | Recall at 10 (%)<br>(95% CI) | Recall at 100 (%)<br>(95% CI) |
| --- | --- | --- | --- |
| Invasion model | 0.899 (0.848–0.942) | 6.05 (3.31–9.65) | 15.89 (11.98–20.19) |
| Naturalisation transfer | 0.389 (0.314–0.466) | 4.33 (3.05–5.71) | 23.35 (19.40–27.52) |
| Nonlinear $F + R$ | 0.478 (0.400–0.561) | 1.58 (0.38–3.56) | 10.11 (6.89–14.07) |
| Linear $F + R$ | 0.490 (0.416–0.573) | 1.89 (0.46–4.03) | 7.24 (4.45–10.60) |
| Nonlinear $F$ | 0.462 (0.382–0.546) | 0.94 (0.39–1.71) | 9.20 (6.13–12.44) |
| Nonlinear $R$ | 0.481 (0.416–0.549) | 0.32 (0.16–0.58) | 3.12 (2.13–4.26) |
| $F$ | 0.467 (0.384–0.553) | 0.94 (0.32–1.75) | 9.37 (5.94–12.93) |
| $-R$ | 0.535 (0.451–0.617) | 0.00 (0.00–0.00) | 0.00 (0.00–0.00) |
| $F - R$ | 0.576 (0.493–0.665) | 0.30 (0.00–0.90) | 2.22 (0.40–5.21) |

Invasion AUC uses 54 countries with both explicit classes. Recall uses all 83 countries. We averaged three repetitions within countries and then weighted countries equally. Intervals use 2,000 country-level bootstrap samples. Naturalisation transfer applies a model trained on naturalisation records to the invasion outcome.

## Supplementary Table 7 | Country-held-out naturalisation screening

| Method | PU-AUC (95% CI) | Recall at 10 (%)<br>(95% CI) | Recall at 100 (%)<br>(95% CI) |
| --- | --- | --- | --- |
| Naturalisation model | 0.975 (0.969–0.979) | 1.84 (1.57–2.10) | 14.74 (13.02–16.52) |
| $F$ | 0.874 (0.856–0.891) | 0.97 (0.68–1.28) | 6.25 (4.96–7.56) |

Both methods use the same eligible candidates in 83 countries. The naturalisation model was fitted without records from test countries. Country weighting and interval estimation follow Supplementary Table 6.

## Supplementary Table 8 | Paired differences in country screening

| Comparator | Metric | Countries | Difference (95% CI) |
| --- | --- | --- | --- |
| Linear $F + R$ | AUC | 54 | 0.409 (0.314–0.503) |
| Nonlinear $F + R$ | AUC | 54 | 0.421 (0.323–0.517) |
| Naturalisation transfer | AUC | 54 | 0.510 (0.405–0.608) |
| $F$ | AUC | 54 | 0.432 (0.327–0.537) |
| $-R$ | AUC | 54 | 0.364 (0.273–0.452) |
| $F - R$ | AUC | 54 | 0.323 (0.226–0.418) |
| Linear $F + R$ | Recall at 10 | 83 | 4.16 (1.40–7.57) |
| Nonlinear $F + R$ | Recall at 10 | 83 | 4.47 (1.98–7.73) |
| Naturalisation transfer | Recall at 10 | 83 | 1.72 (−1.54 to 5.75) |
| $F$ | Recall at 10 | 83 | 5.11 (2.14–8.81) |
| $-R$ | Recall at 10 | 83 | 6.05 (3.31–9.65) |
| $F - R$ | Recall at 10 | 83 | 5.75 (2.91–9.44) |
| Linear $F + R$ | Recall at 50 | 83 | 6.43 (2.32–10.98) |
| Nonlinear $F + R$ | Recall at 50 | 83 | 4.77 (0.53–9.56) |
| Naturalisation transfer | Recall at 50 | 83 | −3.66 (−9.21 to 2.50) |
| $F$ | Recall at 50 | 83 | 4.79 (−0.26 to 10.32) |
| $-R$ | Recall at 50 | 83 | 11.52 (7.81–15.59) |
| $F - R$ | Recall at 50 | 83 | 9.34 (5.57–13.71) |
| Linear $F + R$ | Recall at 100 | 83 | 8.66 (4.04–13.62) |
| Nonlinear $F + R$ | Recall at 100 | 83 | 5.79 (0.44–11.43) |
| Naturalisation transfer | Recall at 100 | 83 | −7.46 (−13.68 to −0.69) |
| $F$ | Recall at 100 | 83 | 6.53 (0.94–12.64) |
| $-R$ | Recall at 100 | 83 | 15.89 (11.98–20.19) |
| $F - R$ | Recall at 100 | 83 | 13.67 (9.58–18.17) |

Each difference is the invasion model estimate minus the comparator estimate. Recall differences are in percentage points and AUC differences are on the AUC scale. Within each of 2,000 paired bootstrap samples both methods use the same countries. Intervals are marginal 95% intervals.

### Supplementary Table 9a | Application agreement

| Comparison | Regions | Mean shared entries out of ten | Mean Jaccard similarity | Median Spearman correlation |
| --- | --- | --- | --- | --- |
| Invasion versus naturalisation | 957 | 0.065 | 0.003 | 0.220 |
| Invasion source comparison | 478 | 2.854 | 0.188 | 0.903 |
| Naturalisation source comparison | 478 | 5.299 | 0.390 | 0.971 |

Known outcomes are retained in all candidate lists. Source comparisons use vegetation-only and vegetation-plus-GBIF summaries of the same regions with fixed model weights.

### Supplementary Table 9b | Worldwide register membership of regional top-ten candidates

| Target | Worldwide register category | Positions | Percent |
| --- | --- | --- | --- |
| Invasion | GISD invasive | 755 | 7.889 |
| Invasion | Neither register | 3,636 | 37.994 |
| Invasion | Other GloNAF naturalised | 5,179 | 54.117 |
| Naturalisation | GISD invasive | 2,052 | 21.442 |
| Naturalisation | Neither register | 5 | 0.052 |
| Naturalisation | Other GloNAF naturalised | 7,513 | 78.506 |

There are 9,570 positions per target. A species may contribute to several regions. GISD invasive designation takes precedence over GloNAF naturalisation.

# Supplementary Data index

| Data | Subject | Contents |
| --- | --- | --- |
| 1 | Naturalisation validation | Matched environmental and full-archive metrics and realised recipient, candidate and positive counts. |
| 2 | Ecological associations | Country and global associations, fitted curves, full-catalogue $F$ and $R$ scores, distribution contrasts, rank thresholds and genus-block resamples. |
| 3 | Country screening | Invasion and naturalisation held-out metrics, paired contrasts and retrieval-curve data. |
| 4 | Alternative references | Species-level scores, logistic associations, bins and curves for the two alternative global summaries. |
| 5 | Regional application lists | 19,140 top-ten list positions across 957 regions and two targets, retaining known records and annotating status. |
| 6 | Application comparisons | Target and source agreement, register composition, focal-species maps, Victoria lists, recovery curves and resident references. |

Supplementary Data are organised into six thematic groups corresponding to the analyses summarised above, and numerical source data underlying the figures are provided separately.

## Source Data

Source Data are provided for all quantitative main-text and supplementary figures (main-text Figs. 2–4 and Supplementary Figs. 1–10; Fig. 1 is a conceptual overview). Individual files and sheets correspond to figures, study populations and panels, with plotted percentages reported as proportions where appropriate.